\documentclass{Template/aa}

\usepackage{graphicx}
\usepackage{txfonts}
\usepackage{hyperref}
\usepackage{natbib}
\usepackage{svg}
\usepackage[thinc]{esdiff}
\usepackage{booktabs}
\usepackage{siunitx}
\usepackage{orcidlink}
\usepackage{tabularx}

\bibpunct{(}{)}{;}{a}{}{,} % to follow the A&A style

\begin{document} 

\title{A Statistical Analysis of Dust Attenuation in High-Redshift Galaxies Through CAPERS}

   \subtitle{}

   \author{
        Tim Dewachter \inst{1} \corrauth{tim.dewachter@lam.fr}
        \and
        Jean-Claude Bouret \inst{1} \email{jean-claude.bouret@lam.fr}
        \and
        Denis Burgarella \inst{1} \email{denis.burgarella@lam.fr}
        \and
        Pablo Arrabal Haro \inst{12} \inst{13} \email{pablo.arrabalharo@nasa.gov}
        \and 
        Davide Bevacqua \inst{5} \email{davide.bevacqua@inaf.it}
        \and
        Yingjie Cheng \inst{8} \email{yingjiec@uw.edu}
        \and
        Mark Dickinson \inst{2} \email{mark.dickinson@noirlab.edu}
        \and
        Callum T. Donnan \inst{2} \email{callum.donnan@noirlab.edu}
        \and
        Mauro Giavalisco \inst{9} \email{mauro@astro.umass.edu}
        \and 
        Nimish P. Hathi \inst{11} \email{nphathi@gmail.com}
        \and 
        Benne W. Holwerda \inst{4} \email{bwholw01@louisville.edu}
        \and
        Anton M. Koekemoer \inst{3} \email{koekemoer@stsci.edu}
        \and 
        Ray A. Lucas \inst{3} \email{lucas@stsci.edu}
        \and
        Sara Mascia \inst{14} \email{sara.mascia@ista.ac.at}
        \and 
        Laura Pentericci \inst{6} \email{laura.pentericci@inaf.it}
        \and
        Borja Pérez-Díaz \inst{6} \email{borja.perezdiaz@inaf.it}
        \and
        Anthony J. Taylor \inst{10} \email{anthony.taylor@austin.utexas.edu}
        \and
        L. Y. Aaron Yung \inst{7} \email{yung@phys.nthu.edu.tw}
        }

   \institute{
        Aix Marseille Univ, CNRS, CNES, LAM, Marseille, France %1
        \and
        NSF's National Optical-Infrared Astronomy Research Laboratory, 950 N. Cherry Ave., Tucson, AZ 85719, USA %2
        \and
        Space Telescope Science Institute, 3700 San Martin Drive, Baltimore, MD 21218, USA %3
        \and
        Department of Physics and Astronomy, University of Louisville, Louisville, KY, USA %4
        \and
        INAF - Osservatorio Astronomico di Brera, via Brera 28, 20121 Milano, Italy %5
        \and 
        INAF - Osservatorio Astronomico di Roma, via Frascati 33, I-00078, Monteporzio Catone, Italy %6
        \and
        Institute of Astronomy and Department of Physics, National Tsing Hua University, Hsinchu 30013, Taiwan %7
        \and 
        Department of Astronomy, University of Washington, Seattle, WA 98195, USA %8
        \and
        University of Massachusetts Amherst, 710 North Pleasant Street, Amherst, MA 01003-9305, USA %9
        \and 
        Department of Astronomy, The University of Texas at Austin, Austin, TX, USA %10
        \and
        Astronomical Sciences Section, U.S. National Science Foundation (NSF), Alexandria, VA 22314, USA %11
        \and 
        Center for Space Sciences and Technology, UMBC, 5523 Research Park Dr, Baltimore, MD 21228 USA % 12
        \and
        Astrophysics Science Division, NASA Goddard Space Flight Center, 8800 Greenbelt Rd, Greenbelt, MD 20771, USA % 13
        \and
        Institute of Science and Technology Austria (ISTA), Am Campus 1, A-3400 Klosterneuburg, Austria % 14
   }

  \date{Received <DATE>; accepted <DATE>}

% \abstract{}{}{}{}{} 
% 5 {} token are mandatory
  \abstract
   {Dust attenuation laws in galaxies have been extensively studied in the low-redshift ($z<2$) Universe. However, JWST now allows us to probe the Universe at higher redshifts ($z>4$) and for larger samples, enabling such studies to be extended to the epoch of reionization.}
   {We study the evolution of attenuation tracers at different cosmic epochs, spanning $z = 4 - 11$. We investigate how the UV slope and attenuation curve slope evolve with redshift and what this reveals about dust in the early Universe.}
   {Using the CAPERS spectroscopic dataset, combined with JWST NIRCam, MIRI, HST, CFHT and Spitzer photometry, we investigate the results of SED fitting with CIGALE. After assessing the validity of these fits using independently measured spectral features, including the UV slope, emission lines and restframe FUV flux, we exploit the large size of our sample to study how the average galaxy dust attenuation changes with cosmic time.}
   {We find that both measured and intrinsic UV slopes become bluer with increasing redshift. The early Universe appears to be dominated by galaxies with flat attenuation curves, pointing towards a dust population dominated by SN-produced large dust grains. Combined with the large uncertainty on the intrinsic UV slope $\beta_0$ due to the stochasticity of Star Formation Histories at these epochs, we question if the usual $\rm IRX - \beta_{UV}$ relations still serves as a reliable diagnostic in the high-z Universe.}
   {}

   \keywords{   Galaxies --
                Galaxies: high-redshift --
                dust, extinction --
                early Universe
               }

   \maketitle
   \nolinenumbers
%
%________________________________________________________________

\section{Introduction}
\label{introduction}

Since the advent of the James Webb Space Telescope \cite[JWST][]{JWST1,JWST2}, observations have extended our view of the high-redshift Universe, revealing both galaxies at record-breaking redshifts ($z \sim 14$ corresponding to $\sim 300$ Myr after the Big Bang, \cite[][]{Carniani2024,Naidu2026}) and previously unknown populations such as Little Red Dots \cite[][]{Matthee2024,Kocevski2025}. Contrary to predictions obtained by extrapolating local UV luminosity functions, JWST observations have revealed an excess of bright galaxies ($M_{\rm UV}\lesssim-20$) at high redshift \cite[][]{Finkelstein2023,Weibel2026,Whitler2025,Leung2023}, although some surveys already hinted at this abundance \cite[][]{Donnan2024}. Proposed explanations include stochastic star formation histories (SFH) \cite[][]{Carvajal2025,Shen2023}, higher star formation efficiencies \cite[][]{Kar2025,Mason2023}, top heavy initial mass functions (IMF) \cite[][]{Hutter2025} and active galactic nuclei (AGN) contamination \cite[][]{Maiolino2024,Harikane2022}.

More recently, reduced dust attenuation has been proposed as another possible explanation \cite[][]{Morales2024}. Two major models have been proposed : an \textit{Attenuation Free} model \cite[][]{Ferrara2025}, in which geometry is the main driver of the low dust attenuation, and a \textit{Stardust} model \cite[][]{Burgarella2025}, in which the dust grain size distribution and population are mainly responsible for the low attenuations, with geometry only having a second-order effect.
In the \textit{Attenuation Free} model, dust is blown out of the galaxy by radiative pressure, forming kiloparsec-scale dust-free "chimneys" through which the strong UV emission from young stars can be observed, providing a natural explanation for so-called blue monsters \cite[][]{Ziparo2023}. The \textit{Stardust} model, however, describes the low dust attenuation as a consequence of intrinsically low UV opacity \cite[][]{Burgarella2026}. In the early Universe, stars are not yet old enough to reach the asymptotic giant branch (AGB) stage ($575  \text{ Myr}$ for an initial mass of $\rm 2M_\odot$ down to $58 \text{ Myr}$ for $6 M_\odot$, from \citet[][]{DellAgli2019}), and metallicities are too low to allow for efficient dust growth in the interstellar medium (ISM). The only available contributors for dust formation are therefore core-collapse supernovae, which occur on much shorter timescales ($t \sim 30 \text{ Myr}$; \cite[][]{Langeroodi2024}). However, when a supernova shockwave interacts with the ISM, part of its energy is reflected in a \textit{reverse-shock}, which has been shown to preferentially destroy small dust grains, by up to $90-95\%$ \cite[][]{Micelotta2016, Vasiliev2024, Kirchschlager2019}, leaving predominantly large grains ($a \gtrsim 0.1 \rm µm)$. The presence of large grains and the depletion of small grains then lead to a flattening of the dust extinction curve. Combined with an intrinsically low dust mass \cite[][]{Burgarella2026b}, this results in a lower UV opacity.

Dust attenuation laws have been empirically derived in the low-to-intermediate-redshift Universe, providing baselines for SED fitting. Examples of such laws include \cite[][]{Calzetti2000} ($z<0.03$), mostly used for starburst and Milky-Way-like galaxies, and \cite[][]{Pei1992} ($z<0.001$), which describes more SMC or LMC-like galaxies. However, such laws have only recently begun to be measured for higher redshift sources. \citet[][$1.4 < z < 2.6$]{Reddy2020}; \citet[][$1.5<z<4.4$]{Reddy2026}; \citet[][$2<z<7$]{Rodighiero2026}; \citet[][$z>10$]{Sommovigo2026} and \citet[][$z=4.41$]{Sanders2025} find, on average, flatter attenuation curves in the UV-optical, with little evidence for any $2175 \AA$ UV bumps. Such differences are expected, as the early Universe had different dust grain size distributions and dust-to-star geometries, both of which affect the attenuation law \cite[][]{Hirashita2021}.

In this paper, using JWST NIRSpec Prism spectroscopy and SED fitting, we aim to (i) study the evolution of dust attenuation with redshift, from $z \sim 4$ up to $z \sim 11$, identifying extremely blue objects and galaxies with extremely flat attenuation curves and (ii) investigate the \textit{Stardust} model through the presence of Galaxies with Extremely Low Dust Attenuation (GELDA), comparing them to previous works and models from \citet[][]{Burgarella2025,Burgarella2026}. We also present a set of objects of interest - LRDs, AGNs, Blue Monster galaxies - from the CAPERS dataset to the broader community for future studies in Appendix \ref{notable_objects}. 

The paper is structured as follows : we first introduce our spectroscopic and photometric data in Section \ref{data}, followed by a description of our SED and line-fitting tools and methodology in Section \ref{analysis}. We then present general results from our dataset in Section \ref{sample_presentation}, followed by more detailed results in Section \ref{galaxy_properties}. We present a curated selection of interesting objects for further study in Section \ref{notable_objects}. Finally, we discuss and summarize our results in Section \ref{discussion} and \ref{conclusion}.

We assume the same cosmology as in CIGALE, WMAP7 from \citet[][]{Komatsu2011}. All magnitudes are given in the absolute bolometric (AB) system \cite[][]{Oke1983}.

\section{Data}
\label{data}
\subsection{CAPERS Spectroscopic Survey}

The CANDELS-Area Prism Epoch of Reionization Survey (\textit{CAPERS}) \cite[][]{Dickinson2024} is a JWST Cycle 3 Treasury spectroscopic program observing up to 10,000 galaxies in previous NIRCam covered fields. Using NIRSpec's Multi Shutter Array (MSA), 3 different fields were observed at a low spectral resolution with PRISM ($\rm R \sim 30-300$, $\rm 0.6 < \lambda < 5.3  µm$). The fields, the Ultra-Deep Survey (UDS), the Extended Groth Strip (EGS) and the Cosmic Evolution Survey (COSMOS), were all 3 previously observed with HST in CANDELS \cite[][]{Koekemoer2011,Grogin2011} and later with JWST PRIMER \cite[][]{Dunlop2021} for UDS and COSMOS, and CEERS \cite[][]{Finkelstein2025} for EGS.

To extract the spectra from the raw data, the default JWST pipeline was applied (version \textit{1.17.1} with CRDS context \textit{jwst\_1350.pmap} for EGS and COSMOS, version \textit{1.16.1} with CRDS context \textit{jwst\_1312.pmap} for UDS), factoring in some slight modifications : a modified FFLAT was used in order to reduce errors introduced by the Flat Field step, plus all objects were treated as point sources, meaning spectra are in units of flux ($\rm Jy$) instead of surface brightness ($\rm MJy/sr$) and no Barshadow correction was applied. A point source Pathloss correction was used, which might bias measurements of most extended sources. Finally, most spectra were extracted using a boxcar window centered on a Gaussian best fit of the spatial distribution (after median filtering and spectral collapsing, on a 5-7 pixels wide window around the expected source location), with a width of $2\sigma$. If the Gaussian fit fails, a classic 4 pixels wide boxcar window centered on the expected source position is used as a fallback. A more detailed explanation of the data reduction will be given in a future CAPERS publication. % Dickinson et al? Arrabal Haro et al?

% UPDATE
% Needs updating when new redshifts are added
\begin{figure}
    \centering
    \includegraphics[width=\hsize]{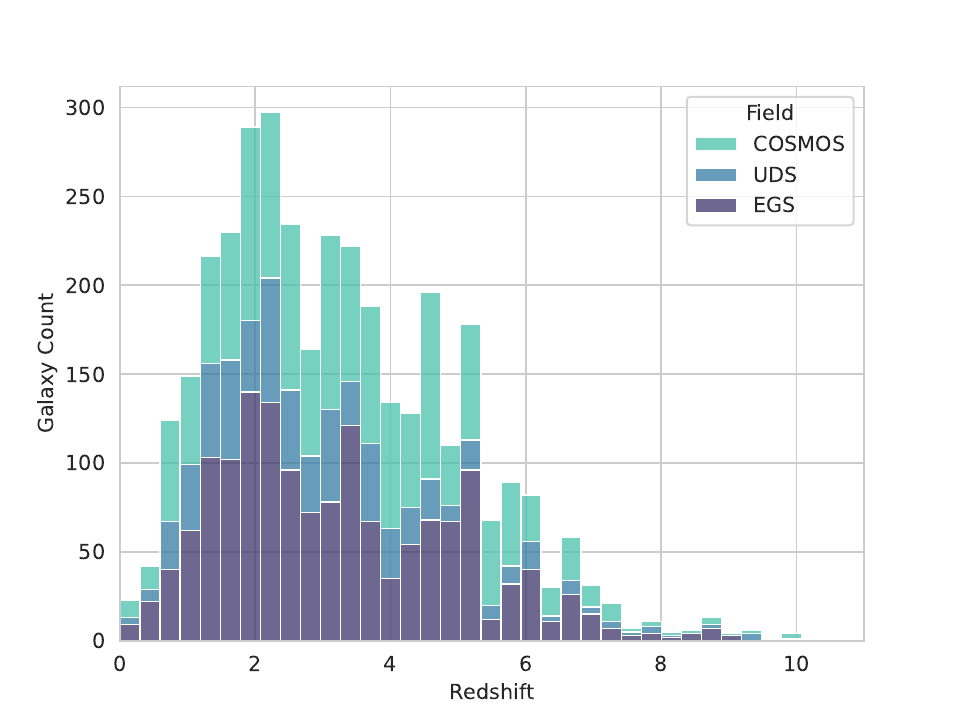}
    \caption{Stacked histogram of the spectroscopic redshift distribution for all 3 fields. All redshifts have been manually vetted by the CAPERS team. Each field is color coded a different shade of blue, showing their relative proportion in relation to the amount of objects in a given bin.}
     \label{fig:redshift_distribution}
\end{figure}

% UPDATE
% Update when new observations are added
From this set of 6725 currently observed objects at the time of writing (see Fig. \ref{fig:redshift_distribution}), we select a subset of 1103 galaxies at $z>4$. Those redshifts were determined using different tools by different members of the team, relying on the spectra and the photometry (cf. Section \ref{photometry}). Multiple line fitting such as LiMe by \citet[][]{Fernandez2024} or R. Simons' bespoke code (priv. comm.), spectrum matching such as MARZ by \citet[][]{Hinton2016} or A. Taylor and H. Akins' bespoke code (priv. comm.), and SED fitting tools such as CIGALE by \citet[][]{CIGALE-Boquien2019, Burgarella2025} (Section \ref{cigale}), BAGPIPES by \citet[][]{Carnall2018} and MSAEXP by \citet[][]{Brammer2022}. The fitted redshifts were then compared and manually flagged by the CAPERS team using \citet[PRISMATIC by][]{Mascia2025}, only keeping secure redshifts for objects which show clear spectral features (flags 3, 4 and 9 as defined in \citet{Pentericci2018}). Our subset has a median redshift of $\tilde z  = \rm{med}(z)= 5.15$ with a median absolute deviation of $\Delta z = \rm{med} |z -\tilde z| = 0.65$.

\subsection{Additional Photometry}
\label{photometry}

In addition to the CAPERS' spectra, several NIRCam / HST photometry points were acquired from CEERS and PRIMER - as described in \cite[][]{Finkelstein2024} - for all three fields. For EGS objects which fell outside the NIRCam coverage, we also included HST ACS/WFC3, Spitzer IRAC, and CFHT Megacam/WIRCAM bands taken from the CANDELS catalogs \cite[][]{Stefanon2017}.
Moreover, we retrieved JWST MIRI fluxes, covering 10\% of the $z>4$ sample in F770W,  9\% in F1800W, 6 objects in F560W, 2 in F1000W, 1 in F1280W, F1500W and F2100W. These fluxes were obtained by manually extracting and crossmatching objects using SExtractor \cite[][]{Bertin1996}. For UDS and COSMOS, SExtractor was run in dual mode using PRIMER's NIRCam F277W fields as a detection map. Both the detection and measurement image weight maps were used. We adopted the computed FLUX\_AUTO, after setting the Kron factor to 2.5 and the minimum Kron radius to 3.5 pixels. Once bad extractions (e.g. negative fluxes, flagged sources) were discarded, we cross matched the final catalog with the positions of the CAPERS objects, keeping the closest source to each object up to a separation of $0.23''$ (half a NIRSpec MSA slit width).
For EGS, we used the available CEERS MIRI data tables, as described in \cite[][]{Yang2023}, cross matched using the same criteria.
All photometric measurements were included in the CIGALE input catalog and fitted together with the corresponding spectra.

\section{Analysis}
\label{analysis}
\subsection{CIGALE}
\label{cigale}

In order to derive useful physical parameters from our sample of galaxies, we use a new version of SED fitting tool CIGALE \cite[][]{CIGALE-Boquien2019,Burgarella2025} that now accepts both photometric and spectroscopic measurement. Because the apertures used to measure the photometric fluxes differ from those used for the spectra, the two datasets require a relative normalization. CIGALE assumes that the photometric fluxes $\rm F_i$ with uncertainties $\rm \sigma_{F_i}$ are more reliable than the spectroscopic measurements, and computes pseudo-photometric fluxes $\rm \Phi_i$ with uncertainties $\rm \sigma_{\Phi_i}$ by integrating the spectra through the filter transmission curves (with effective wavelength $\lambda_i$). Using the \textit{"global"} normalization mode, CIGALE fits a constant in the $\log \lambda_i$ -- $\rm \log \left( F_i/\Phi_i \right)$ space, with weights
\begin{equation}
\rm
    w_i^{-1} = \left( \dfrac{\sigma_{F_i}}{F_i} \right)^2 + \left( \dfrac{\sigma_{\Phi_i}}{\Phi_i} \right)^2    
\end{equation}
 and multiplies the spectrum by the obtained coefficient. This was chosen as opposed to a higher degree polynomial in order to prevent any distortion to the spectrum's shape which would bias subsequent measurements. Different polynomial degrees were compared using the Bayesian information criterion, which revealed that 96\% of our sample did not require a degree higher than 0. Finally, low SNR fluxes are not treated as upper limits, as this was found to heavily bias the computed dust attenuation in favor of strong UV attenuation even for unattenuated galaxies. Every photometric point is thus purely kept as is and used as a measurement, even for low signal to noise. We fit both photometric points and photometric-normalized spectra.

The parameter grid adopted for the CIGALE analysis is given in Table \ref{tab:pcigale}. We briefly overview the modules used. We assume a parametric star formation history (SFH) model, described as a delayed rise and fall in SFR followed by a final optional burst, which then gets convolved with a Bruzual \& Charlot Single Stellar Population model \cite[][]{BruzualCharlot2003}, using a Chabrier IMF \cite[][]{Chabrier2003}. Emission lines, gas metallicity and ionization are then computed using the nebular module \cite[][]{Theule2024}, and we assume the simple case where no Lyman continuum photons either escape the galaxy or get absorbed by the dust. Dust attenuation is then modeled using a modified Calzetti attenuation law \cite[][]{Calzetti2000,Leitherer2002} on the stellar continuum (see Section \ref{attenuation_law}), assuming that the extinction law for the nebular component is SMC-like, as it has been shown to accurately model the attenuation law in high redshift sources \cite[][]{Gallerani2010}. We justify this choice later on in Section \ref{nebular_attenuation_law}. A dust emission module was used, \cite[updated empirical][models]{Draine2014,Draine2007}. Its parameters stayed fixed to \cite[][]{Burgarella2025} values, as a way to compare results and to estimate a dust mass. Finally, the previously found redshifts and corresponding IGM transmission \cite[][]{Meiksin2006} were applied. No AGN module was included, as they seem to constitute only a small subset of our sample (see Figure \ref{fig:main_sequence}).

Every value found by CIGALE, unless stated otherwise, will be the Bayesian estimate.

\subsection{Emission Line Measurements}
\label{line_emission}

% % UPDATE
% % when LiMe is remeasured or a new run is done
\begin{figure}[!h]
    \centering
    \includegraphics[width=\hsize]{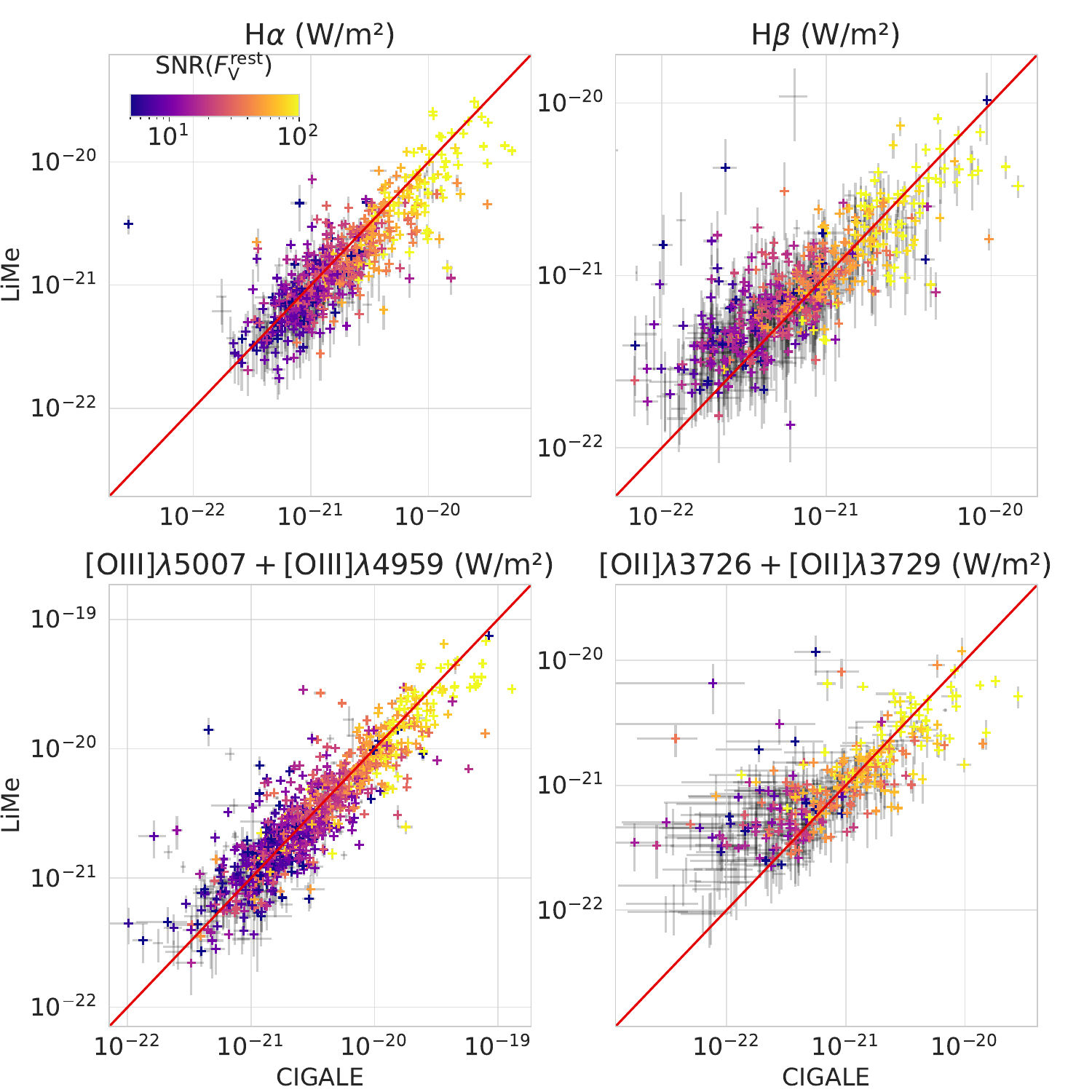}
    \caption{Comparison between CIGALE fluxes and measured LiMe fluxes for $\mathrm{H}\alpha$, $\mathrm{H}\beta$, $\mathrm{[OIII]}\lambda 5007,4959$ and $\mathrm{[OII]}\lambda3726,3729$ in W/m². Each point is color coded by the signal-to-noise ratio on the measured restframe Bessel-V-band Flux, as a proxy to the full spectrum SNR. The continuous red line is the ideal 1:1 relationship. Objects with LiMe-measured $\rm SNR < 2$ were discarded. Each object's measured and estimated errors are shown as black crosses.}
     \label{fig:lime_vs_cigale}
\end{figure}

Using LiMe \cite[][]{Fernandez2024}, we model the emission lines with either a three component gaussian fit to $\mathrm{H}\alpha + [\mathrm{NII}]$ and $\mathrm{H}\beta + [\mathrm{OIII}]$ or a simple gaussian model for $\mathrm{[OII]\lambda3726,3729}$. In the former case, the components of each $\mathrm{[OIII]}$ and $\mathrm{[NII]}$ doublets are constrained to have the same width, while the red-to-blue line ratios are set to $2.98$ and $3.05$ respectively \cite[theoretical ratios from][]{Storey2000}. In both cases, the line wavelengths are fixed. Assuming CIGALE's best fits, we measure all lines on the stellar-continuum-subtracted spectra, restricting our analysis to a nebular continuum and emission-line spectrum. Due to NIRSPEC Prism's low spectral resolution, continuum bands were manually determined on mock spectra generated by CIGALE at different redshifts, making sure to avoid any faint emission lines. The actual continuum and measurement bands are then obtained by interpolating these regions to the redshift. In the case of $\rm [OII]\lambda 3726,3729$, we choose a continuum region of $[-7 \Delta\lambda, -2\Delta\lambda] \bigcup [2\Delta\lambda ,5\Delta\lambda]$ and a line region of $[-2\Delta\lambda,2\Delta\lambda]$, with $\Delta\lambda$ the NIRSpec PRISM's dispersion at the observed wavelength, in order to avoid any other blended nearby spectral features.

Figure \ref{fig:lime_vs_cigale} compares the resulting line measurements with the CIGALE predictions. Using $\rm F_{\mathrm{V}}/\sigma_{F_V}$ (computed by integrating with Monte Carlo the restframe spectrum through the V-band transmission curve) as a proxy to the full signal-to-noise ratio (SNR) in the optical, we find that our measured $\mathrm{H}\alpha$, $\mathrm{H}\beta$ and $\mathrm{[OIII]}\lambda5007,4959$ fluxes are in agreement with CIGALE. The $\mathrm{[OII]}\lambda3726, 3729$ doublet's correlation, although still in agreement at higher fluxes, is slightly poorer at lower intensities ($\rm F < 10^{-21}W/m^2$), with LiMe measuring brighter fluxes compared to CIGALE. This may result from the faintness of $\mathrm{[OII]}\lambda3726, 3729$ relative to the continuum's noise or the uncertainty on $\rm Z_{gas}$.

\subsection{UV slope measurement}
\label{uv_slope}

Independently of CIGALE's measurement of $\rm \beta_{UV}$ (defined in \citet[][]{Calzetti1994}), which relies on too many uncertain and degenerate model parameters (attenuation slope, SFH, stellar metallicity, etc.) limiting the measurable UV slopes, we decided to directly measure the UV slopes from the spectra. Following the Monte Carlo approach of \citet[][]{Saxena2024} and using their larger fitting windows and masks in order to take into account the broadening of emission lines at Prism's low resolutions, we take 10,000 samples per selected pixels in units of $\rm F_\lambda$. A linear fit is then done for each sample in $\rm \log \lambda - \log F_\lambda$ space, giving us a distribution of $\rm \beta_{UV}$. The final value of $\beta$ for each object is then taken as the distribution's mean, and its uncertainty as the standard deviation.

\begin{figure}[!h]
    \centering
    \includegraphics[width=\hsize]{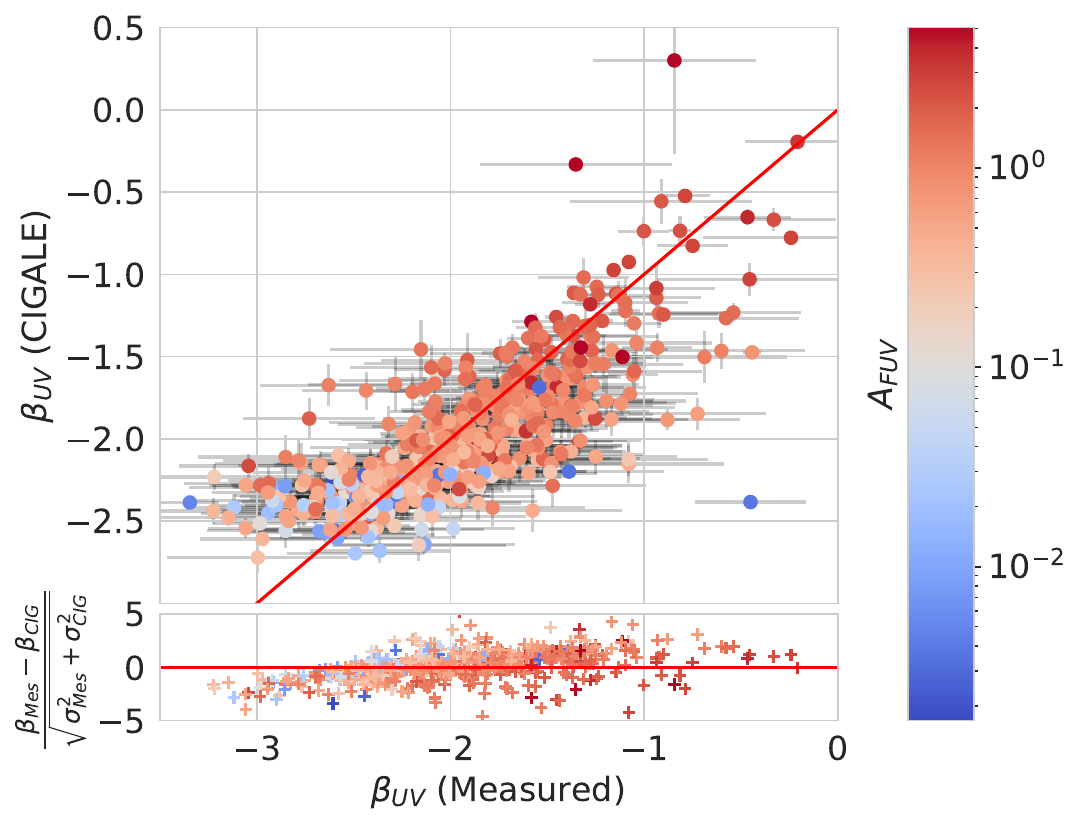}
    \caption{The top plot is a comparison between measured and CIGALE's UV slopes, whereas the bottom plot shows the normalized residuals between the 2 values. (38 points were excluded from the [-5,5] range). Each point is color coded by its GALEX FUV attenuation, showing an expected decreasing trend as $\beta$ decreases. The red line shows the ideal 1:1 relation.}
     \label{fig:beta_uv_comparison}
\end{figure}

We reject $\rm \beta_{UV}$ for which this error exceeds $0.5$ as a way to exclude objects with insufficient SNR, corresponding to a FUV SNR of approximately 10. A comparison between CIGALE's values and measured values is shown in Fig. \ref{fig:beta_uv_comparison}. Both methods yield similar UV Slopes, including the redder slopes. However, CIGALE's slopes seem to plateau around $\beta \sim -2.8$, whereas the measured slope can reach bluer values, sometimes down to $\beta \sim -3$. This results from the adopted SFH and stellar population models as well as the assumption of a negligible Lyman continuum escape fraction, which limit the bluest attainable UV slope to $\beta_{UV} = -2.89$ with our choice of priors.

% UPDATE
% Needs updating when a new run is done

\section{Galactic Main Sequence}
\label{sample_presentation}

\begin{figure}[!h]
    \centering
    \includegraphics[width=\hsize]{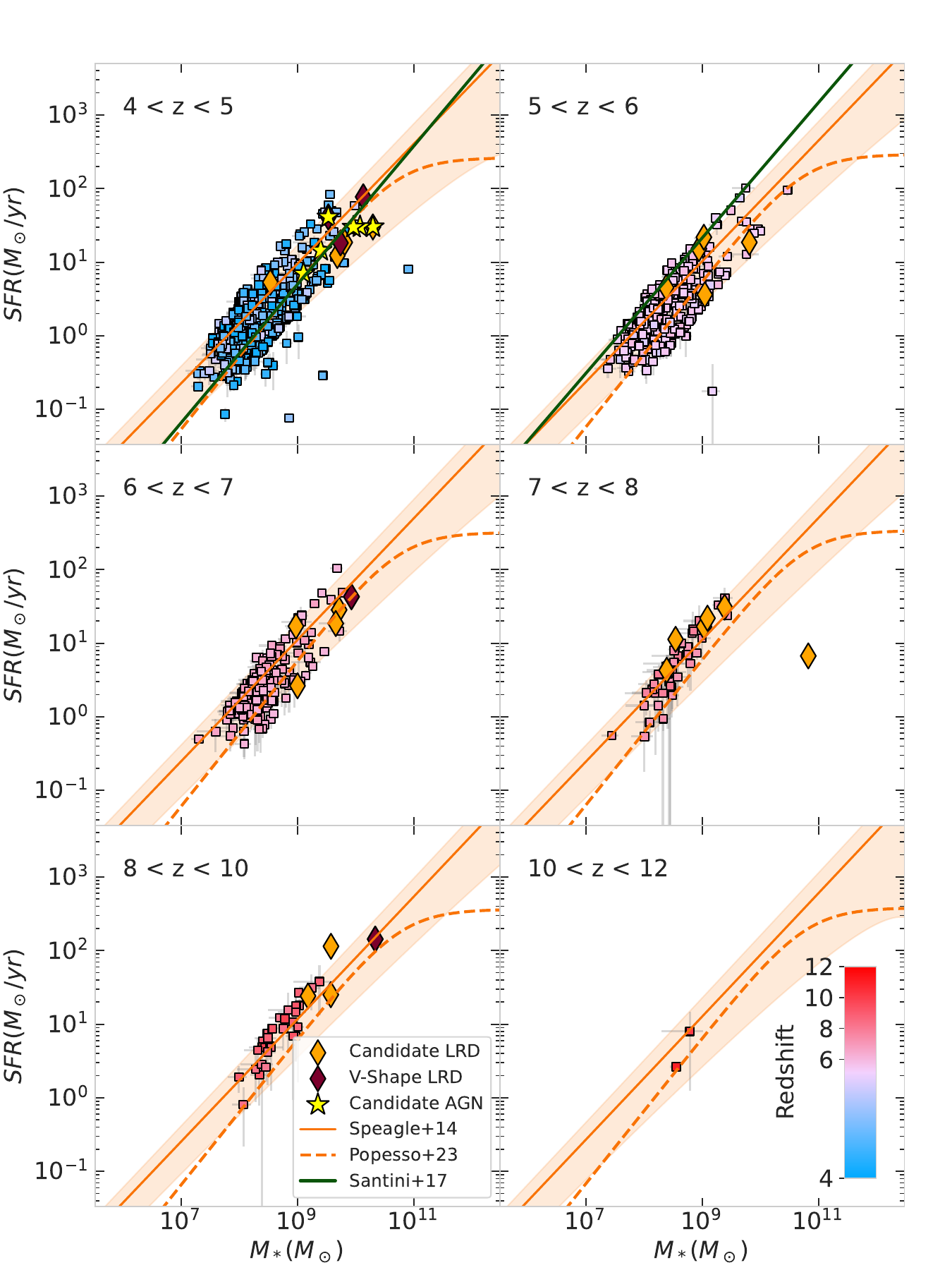}
    \caption{Distribution of our dataset within the $\rm SFR-M_*$ space (both values from the CIGALE fit), binned and color coded by redshift. Each object's error bars are included in transparent gray. Objects which have been selected by the CAPERS team as LRD candidates are shown as orange diamonds and from these, objects which verify the V-shape criteria for LRDs are shown as dark red diamonds. Potential AGN candidates have been marked as yellow stars. The 2 orange colored lines show the empirical main sequence, after correcting from their assumed IMF to a Chabrier IMF. The solid line uses the \citet[][]{Speagle2014} relation for the median redshift of the bin, with the model uncertainties shown as shadowed regions, whereas the dashed line uses \citet[][]{Popesso2023}. The green lines show the models from \citet[][]{Santini2017}.}
    \label{fig:main_sequence}
\end{figure}

We report the CIGALE SFR and stellar mass $\rm M_*$ of our sample in Figure \ref{fig:main_sequence} together with commonly used galaxy main-sequence relations for the corresponding redshift bins, accounting for the IMF adopted in each model. Using the same corrections as \citet[][]{Speagle2014}, we obtain $\rm \log M_{Chabrier} = \log M_{Salpeter} - 0.23 = \log M_{Kroupa} - 0.03$, where the masses are derived assuming \citet[][]{Chabrier2003,Salpeter1995,Kroupa2001} IMFs respectively. 

Two subsets within our sample show signs of being broad-line AGNs and LRDs. For AGNs, assuming that the intrinsic line width adds in quadrature to the artificial broadening caused by PRISM's resolution,  we flag objects whose FWHM $\Delta v_{\mathrm{H}\alpha}$ exceeds $\rm 1500km/s$ by $3\sigma_{\Delta v_{\mathrm{H}\alpha}}$. For LRDs, the CAPERS team provided a list of potential candidates, to which we applied the V-shape criterion, defined as $\rm \beta^{spec}_{UV} < -0.38 - 3 \sigma_{\beta^{spec}_{UV}}$ and $\rm \beta^{spec}_{opt} > 0 + 3 \sigma_{\beta^{spec}_{opt}}$, where $\beta$ is such that $\rm F_\lambda \propto \lambda^\beta$ on a given wavelength region. To compute $\rm \beta_{opt}$ as defined in \citet[][]{Kocevski2025}, we directly use the available spectra instead of the photometry, so that no biases from emission lines are introduced. Inspired by \citet[][]{Calzetti1994}, and using the filter coverage from the original photometric slope determination as a baseline \citet[][]{Kocevski2025}, we construct 4 wavelength windows (see Table \ref{table:beta_opt} and Fig. \ref{fig:cosmos-9836}, Appendix \ref{optical_slope}), redward of the Balmer break, in order to avoid the most common and intense emission lines. The method used for fitting both slopes is described in Section \ref{uv_slope}.

Objects flagged as LRDs and/or AGNs are referenced in Appendix \ref{notable_objects}, Table \ref{table:curious_objects}.

Although \citet[][]{Speagle2014} does not extend beyond $z>5$, our data remain broadly within the model's uncertainties even up to redshift 11, most outliers corresponding to LRDs. Confirmed LRDs and potential AGNs only form a small sample of our total dataset (6 and 7 objects respectively). Due to their blue UV slope, most LRDs fall within the top right of the diagram, signifying active star formation. Moreover, any broad line AGN at a redshift higher than 7 would not be flagged by our analysis, as $\mathrm{H}\alpha$ falls outside NIRSpec's wavelength coverage. These diagnostics provide a first identification of potential exotic sources within our dataset and allow us to understand any possible discrepancy later on. A more thorough analysis (AGN continuum fitting, source compactness, etc.) is beyond the scope of this paper.

\section{Dust Content}
\label{galaxy_properties}

\subsection{Attenuation Law}
\label{attenuation_law}

We reference here the modified attenuation law used on the stellar continuum. We do not assume a UV bump, as it has only been detected within a fraction of high redshift sources \cite[][]{Ormerod2025,Rodighiero2026b}, the bump strength being on average below 0.1 at $z>4$ \citep[][]{Markov2025}. The attenuation law takes the following shape :

$$
\rm
k(\lambda) = \dfrac{A_\lambda}{E(B-V)^{input}} = k^{starburst}_\lambda \times (\lambda/550 \text{nm})^\delta \times \dfrac{E(B-V)_{\delta=0}^{starburst}}{E(B-V)_\delta}
$$

\noindent with $\rm A_\lambda = -2.5 \log(F_\lambda/F_\lambda^0)$ the magnitude of the observed to unattenuated flux in a given band, $\rm k_\lambda^{starburst}$ the \citet[][]{Calzetti2000} attenuation law at wavelengths longer than $150\text{nm}$ combined with the \citet[][]{Leitherer2002} formula between $91.2\text{nm}$ and $150\text{nm}$, $\delta$ the powerlaw exponent modifying the curve, $\rm E(B-V)_{\delta=0}^{starburst}/E(B-V)_\delta$ a normalizing factor such that $\rm E(B-V)$ remains constant for every value of $\delta$ and $\rm E(B-V)^{input}$ the stellar $\rm E(B-V)$ passed as an input from CIGALE. This model thus relies on two free parameters : $\delta$ and $\rm E(B-V)^{input}$.
This differs from the attenuation law applied to nebular emission lines (see Section \ref{nebular_attenuation_law}), as a two-component attenuation model has been shown to better encode the geometry and dust distribution within galaxies \cite[][]{Charlot2000, Groves2012}. 
Although simply applying a scaled attenuation law to emission lines has been proven to be insufficient in some cases \cite[][]{Ji2023}, measuring this effect is outside the scope of this paper and would be challenging considering the low spectral resolution of NIRSpec's Prism.

\subsection{Evolution of the Nebular Attenuation Shape}
\label{nebular_attenuation_law}

\begin{figure}[!h]
    \centering
    \includegraphics[width=\hsize]{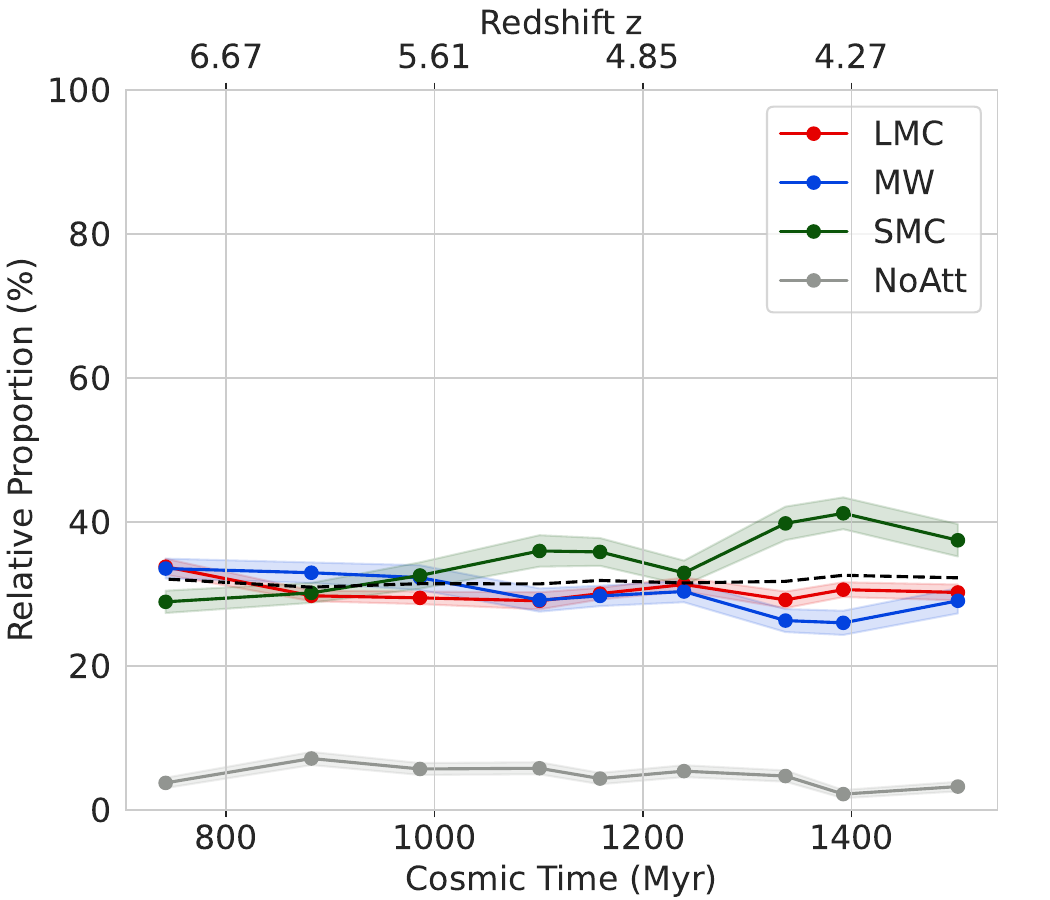}
    \caption{Evolution of the relative proportion of nebular attenuation laws with cosmic time. The green, red, blue and gray lines respectively represent SMC, LMC, MW-like attenuation laws, as well as no attenuation law, with $1\sigma$ errors represented as transparent, colored shading. The black dashed line shows the expected value of $\sim 33\%$ if all 3 laws were equally randomly selected. The median age was chosen for each bin.}
    \label{fig:CompareExtLaw}
\end{figure}

Although stated earlier that we assume an SMC-like attenuation law for emission lines \cite[][]{Pei1992}, three additional CIGALE runs, each using either an LMC-like \cite[][]{Pei1992}, a MW-like \cite[][]{CCM1989} or zero attenuation law as a baseline, were also performed using the exact same priors. This allows us to compare the relative likelihood of each law per galaxy using the best fit $\chi^2$. For a given attenuation law $\alpha$ and galaxy $i$, the likelihood of $i$ having a law $\alpha$ is 

$$
\rm
p_{i,\alpha} = \dfrac{e^{-\chi_{i,\alpha}^2/2}}{\underset{\alpha'}\sum e^{-\chi^2_{i,\alpha'}/2}}
$$

Since there are four possible models (three real models + one null / no attenuation model, which is shown to be constant and negligible across cosmic time ($P_{i,NoAtt} \sim 4.7 \%$), the expected value of each law in the purely random case is $\rm \frac{1-P_{NoAtt}}{3} \approx  31.8\%$. For a given set of objects, the relative proportion associated with attenuation law $\alpha$ is then calculated as 

$$
\rm P_\alpha = \dfrac{1}{N_{set}} \underset{i \in set}\sum p_{i,\alpha}
$$

Using a bootstrapping algorithm of 50,000 iterations, we randomly select $\rm N_{set}$ objects with replacements and compute a distribution of $\rm P_{\alpha}$. The quoted value and uncertainty are then defined as the mean and standard deviation of this distribution. We apply this technique to different cosmic-time bins, all containing the same number of objects, in order to estimate how the nebular attenuation law evolves with redshift (see Fig \ref{fig:CompareExtLaw}).

Galaxies with an SMC-like nebular attenuation law are marginally the most common in the $z = 4-5$ Universe, in agreement with previous studies and our initial assumption, although not by a large margin. The fraction of MW-like galaxies appears to slightly increase, exceeding that of SMC-like galaxies around $z \sim 5.5$. Past this point, the relative proportion of all three models seems to converge towards the equal likelihood case. Thus at higher redshifts, our data no longer constrains the nebular attenuation well enough to differentiate between models. In particular, above $z\sim 7$, $\mathrm{H}\alpha$ gets redshifted outside NIRSpec's coverage, removing a key tracer (through the $\mathrm{H}\alpha/\mathrm{H}\beta$) of nebular attenuation. The other Balmer lines are often too faint and blended to provide similarly strong constraints. Moreover, the hydrogen Paschen lines are no longer observable past redshift $5-6$, removing another set of tracers of nebular attenuation.

\subsection{Intrinsic UV Slope Evolution with Cosmic Time}

% UPDATE
% Needs updating when a new run is done
\begin{figure}[!h]
    \centering
    \includegraphics[width=\hsize]{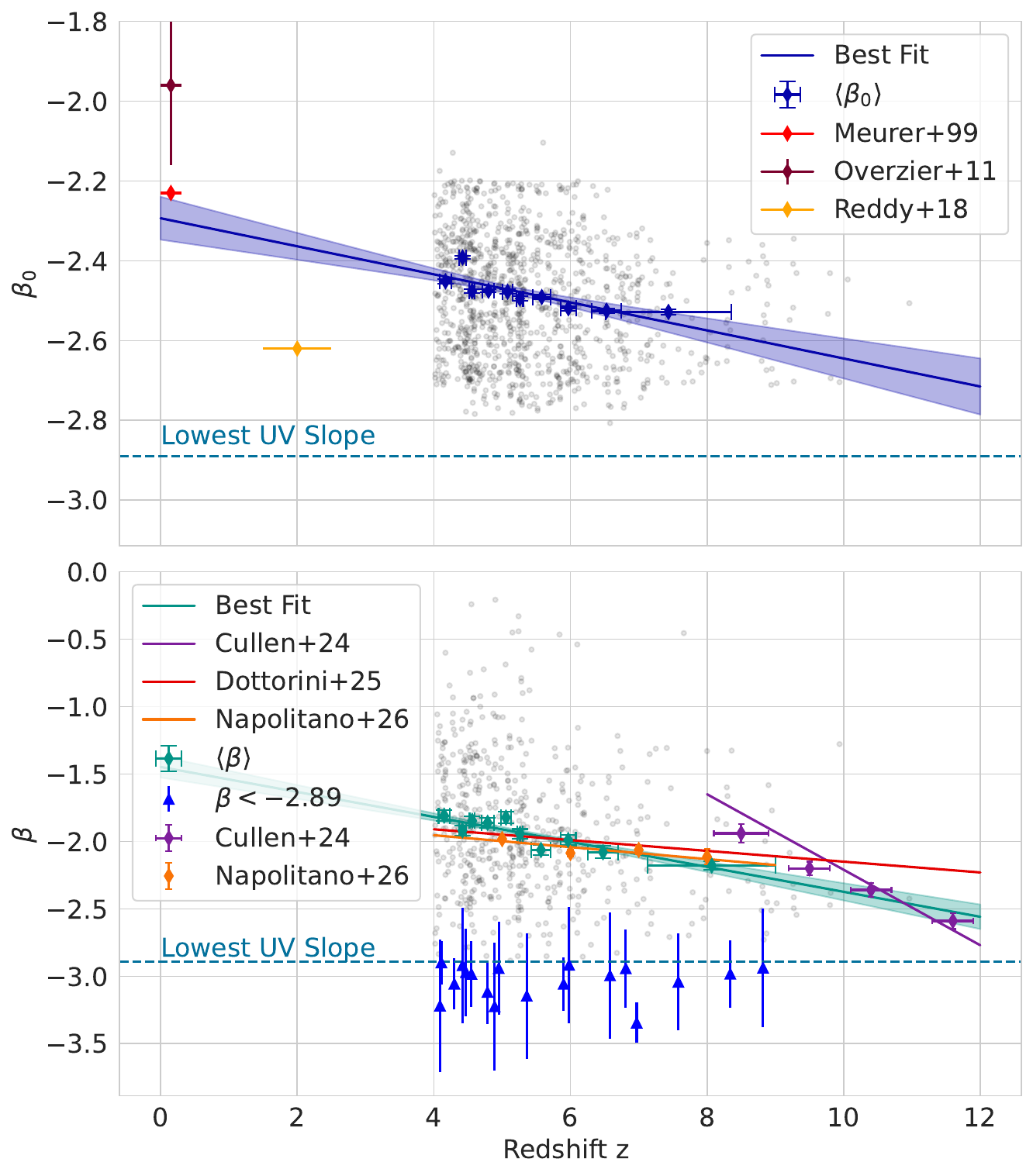}
    \caption{Redshift evolution of the intrinsic UV slope $\beta_0$ computed by CIGALE (top panel) and the observed UV slope $\beta_{UV}$, after removing the most uncertain objects ($\sigma_\beta > 0.5$, bottom panel). Each object is shown as a black point, whereas the average slope per redshift bin (with value and error computed through a Monte Carlo simulation) is shown as a blue square. We kept the mean redshift and standard deviation for each redshift bin. The blue line represents the linear best fit for the bin-averaged slopes. The lowest UV slope attainable with our current prior, $\beta_{UV}=-2.89$, is shown as a horizontal dashed blue line. \textbf{Top Panel} : The y axis was truncated to $\beta_{0}<-1.8$, so as to better show the majority of the scatter, excluding 11 objects. The red, dark red and orange points are the intrinsic values used in \citet[][]{Meurer1999,Overzier2011,Reddy2018} respectively. \textbf{Bottom Panel} : Objects with UV slopes measured below $-2.89$ are shown with their error bars as blue triangles. The red line represents the relation found by \citet[][]{Dottorini2025}. The orange diamonds and line represent the averaged slopes and best fit from \citet[][]{Napolitano2026}. We also plot the high redshift averaged slopes and full sample best fit found by \citet[][]{Cullen2024} in purple.}
     \label{fig:beta0_with_z}
\end{figure}

%\begin{figure}
%    \centering
%    \includegraphics[width=\hsize]{Plots/beta_Muv.pdf}
%    \caption{$\rm M_{FUV} - \beta$ scatter of our sample, where each black point is an object with its error. The blue squares represent the mean values in each $\rm M_{UV}$ bin, and the blue line is the best fit for those values. The red line is the relation found in \cite[][]{Dottorini2025} whereas the purple line is the one found in \cite[][]{Cullen2023}. We find for our sample $r=-0.17\pm0.02$.}
%    \label{fig:beta_muv}
%\end{figure}

A main assumption in the $\rm IRX - \beta$ relation (see Section \ref{irx_beta}) is the intrinsic UV slope $\beta_0$. Historically, values ranging from $-2.3$ to $-2.7$ have commonly been adopted : $-2.23$ for \citet[][]{Meurer1999}, $-2.62$ for \citet[][]{Reddy2018}, slightly redder at $-1.96$ for \citet[][]{Overzier2011}. This large scatter is mainly due to the degenerate nature of $\beta_0$, whether through the varying SFH and IMF, where bursty galaxies yield a bluer UV slope, than through metallicity, where higher metallicities cool the gas more efficiently, reddening the slopes. An extensive analysis of these effects can be found in \citet[][]{Wilkins2012, Salim2019b}.

Here, we investigate how the intrinsic UV slope evolves with redshift. In Fig \ref{fig:beta0_with_z}, we consider both the CIGALE estimated $\beta_0$ and the spectroscopically measured $\beta$ (removing any UV slope with error above 0.5). For $\beta_0$, we find a best fit relation of $\beta_0 = (-0.04 \pm 0.01) \times z + (-2.28 \pm 0.06)$. For $\beta$, we find $\beta =(-0.09 \pm 0.02) \times z + (-1.45 \pm 0.09)$. Our results are compatible with \citet[][]{Napolitano2026} Both the attenuated and the unattenuated UV slopes therefore become bluer in the early Universe, as expected if metallicity and dust content decrease towards earlier cosmic times.

Although the measured UV slope is, on average, less precise than the model estimated one, 19 objects have measured slopes below the bluest value allowed by our priors. While the majority lie within $1\sigma$ of this limit, one object, EGS-67844, sits at $\beta=-3.34\pm0.15$, corresponding to a $3\sigma$ deviation and making it the bluest UV slope in our sample. We discuss this further in Appendix \ref{notable_objects}.

%We can also look at the non-attenuation corrected $M_{FUV} - \beta$ diagram (Fig \ref{fig:beta_muv}). A Pearson Correlation test yields $r=-0.17 \pm 0.02$ (uncertainties obtained by Monte Carlo with 10 000 samples). Binning by $M_{UV}$ and fitting a 1st degree polynomial to the mean values gives us $\rm \beta = (-0.06 \pm 0.02) \times M_{UV} + (-3.0 \pm 0.3)$, in full accordance with \cite[][]{Dottorini2025} but less so with \cite[][]{Cullen2023}. This discrepancy could probably be explained by the lower statistics and higher redshifts used by Cullen et al.

\subsection{Attenuation Slope}

\begin{figure}[!h]
    \centering
    \includegraphics[width=\hsize]{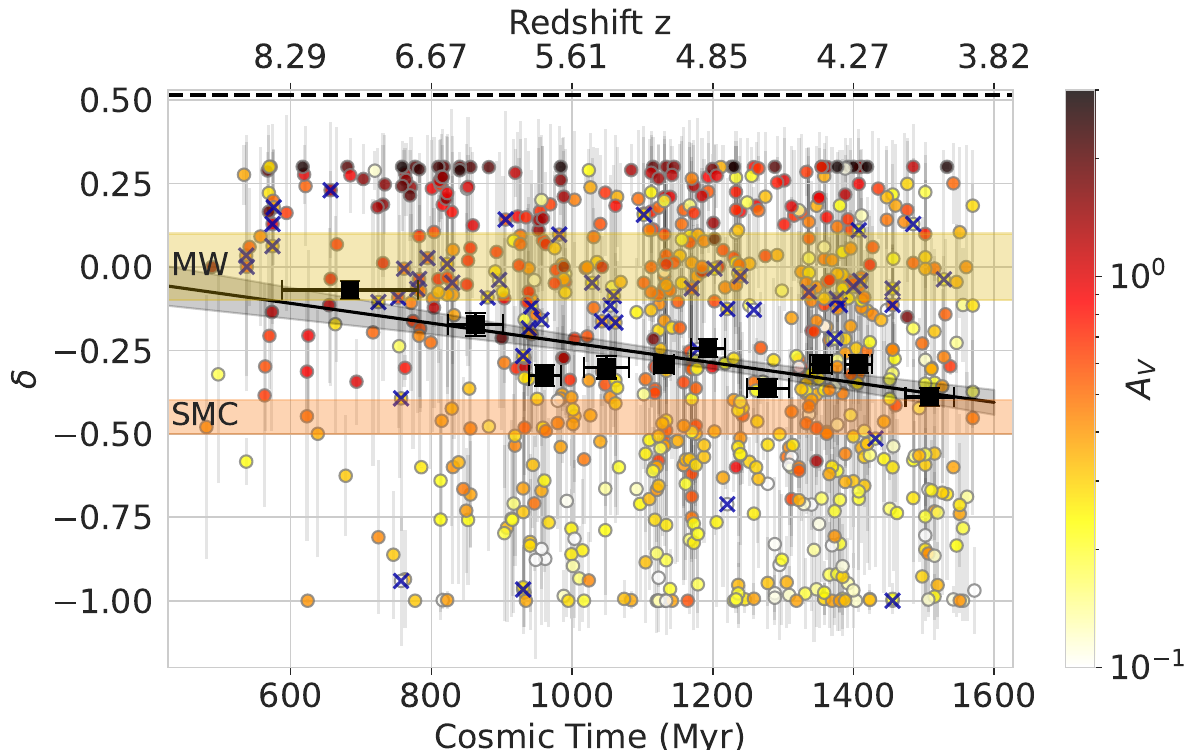}
    \caption{Attenuation slope variation with cosmic time. Each point is color coded by their V-band attenuation. GELDAs (see Section \ref{gelda}) are represented as blue crosses. Black squares represent the average value for cosmic time bins of same population size, where the cosmic time component is the average and standard deviation from the bin and the slope component is obtained from a Monte Carlo simulation. The solid black lines are the best linear fits for those binned values. The orange and yellow areas represent the expected values for SMC-like and MW-like galaxies, taken from \citet[][]{Salim2018}. The dashed black lines represent the nonphysical limit where UV attenuation gets lower than the V-band attenuation $\rm \delta_{max}=0.52$. Objects with $\sigma_\delta > 0.4$ were discarded as to not bias by uncertain fits.}
    \label{fig:attenuation_with_time}
\end{figure}

One of the most uncertain and degenerate attenuation parameters is the attenuation slope. In our case where we modify a Calzetti attenuation law with a powerlaw $\rm \left(\lambda/550nm \right)^\delta$, we use $\delta$ as a proxy for this slope (relative to the default Calzetti law slope), with increasing $\delta$ corresponding to a flatter attenuation curve. For the remainder of our analysis, we limit $\rm \delta<\delta_{max}=0.52$, where $\rm \delta_{max}$ corresponds to the flattest slope allowed by our model before the optical / IR ($\rm \lambda \gtrsim 180nm$) becomes more attenuated than the UV ($\rm \lambda \lesssim 180nm$). We determine this value through an iterative process on the derivative of $\rm k(\lambda)$, searching for values of $\delta$ at which it becomes positive. We also select $\sigma_\delta < 0.4$ in order to remove any objects for which an accurate attenuation slope can not be determined. Indeed, at our current priors, if we assume a uniform distribution, the uncertainty on $\delta$ would be $\sigma_\delta = 0.45$ \cite[][]{CIGALE-Boquien2019,Noll2009}. Filtering for objects with an uncertainty lower than 0.4 ensures that the probability distribution function of the slope isn't uniform.

From Figure \ref{fig:attenuation_with_time}, $\delta$ exhibits a clear trend towards flatter attenuation laws at earlier cosmic time, based on their Monte Carlo averages. This seems mainly due to a lower scatter in $\delta$ between $\rm 500-800 Myr$. We confirm this through a Monte Carlo Pearson correlation coefficient of $-0.12 \pm 0.02$ ($-0.16 \pm 0.02$ if we select $\sigma_\delta < 0.4$) on the full data. Combined with Fig \ref{fig:CompareExtLaw}, this provides a broader picture of the evolution of the average galaxy attenuation law with cosmic time. From $\rm z \sim 4$ to $\rm z \sim 5$ ($1200-1600 \text{Myr}$), the attenuation curve remains steep and SMC-like for both the stellar and nebular attenuation. However, beyond this epoch, when all three nebular attenuation models can no longer be reliably distinguished, the stellar continuum attenuation curve continues getting flatter, reaching MW levels between $z\sim7$ and $z\sim10$ ($400-800 \text{Myr})$. 

%Applying a similar Monte Carlo approach to the average standard deviation in each redshift bin does not reveal any significant evolution in the population scatter. The diversity of galaxy attenuation laws thus does not appear to decrease at high redshift. It remains unclear whether this results from selection biases or low statistics, since a lower diversity at high redshift, since the amount of dust formation channels is reduced (See Section \ref{gelda}).

This is consistent with a dust population composed of mainly large grains, such as those produced by reverse shock supernovae or Wolf-Rayet ionization fields, which can produce dust on short timescales \cite[][]{Witstok2023,Burgarella2026}. However, we note that this flattening could also be explained by dust-to-star geometry, such as in the \textit{Attenuation Free} model described in Section \ref{introduction}. From \citet[][]{Burgarella2026}, assuming a local Universe UV opacity for dust ($\rm \kappa_{UV} \gtrsim 10^5 cm^2 g^{-1}$) systematically overpredicts the FUV dust attenuation at high redshift by a difference of around $2 \text{ mag}$, independently of the assumed geometry. Only an intrinsically low UV opacity ($\rm \kappa_{UV} \sim 10^3 - 10^4 cm^2 g^{-1}$) explains the observed low UV attenuation.

\subsection{Powerlaw Slope Probability Distribution}

Since there exists a strong degeneracy between the "no attenuation" case and the "flat attenuation law" case, positive values of $\delta$ should be treated with caution. One way to verify the reliability of the $\delta$ computed by CIGALE is to generate the posterior probability distribution function of $\delta$ for each object with $\delta>0$. With our current priors, only 2 grid points fall on the positive side : $\delta=0$ and $\delta=0.3$. If the actual value of $\delta$ lies in between these points and we assume that they contain the dominant information from the true PDF ($\rm P_{\delta=0} + P_{\delta=0.3} \approx 1$), the corresponding uncertainty is $\rm \sigma_\delta = 0.3 \times\sqrt{P_{\delta=0} \cdot (1-P_{\delta=0})}$, with $\rm P_{\delta=0}$ the probability associated with the value $\delta=0$ \cite[][]{CIGALE-Boquien2019,Noll2009}. The maximum uncertainty is therefore obtained for $P_{\delta=0}=0.5$, giving $\rm \sigma_\delta = 0.15$. Thus we filter for objects with an uncertainty below this value.

\begin{figure}[!h]
    \centering
    \includegraphics[width=\hsize]{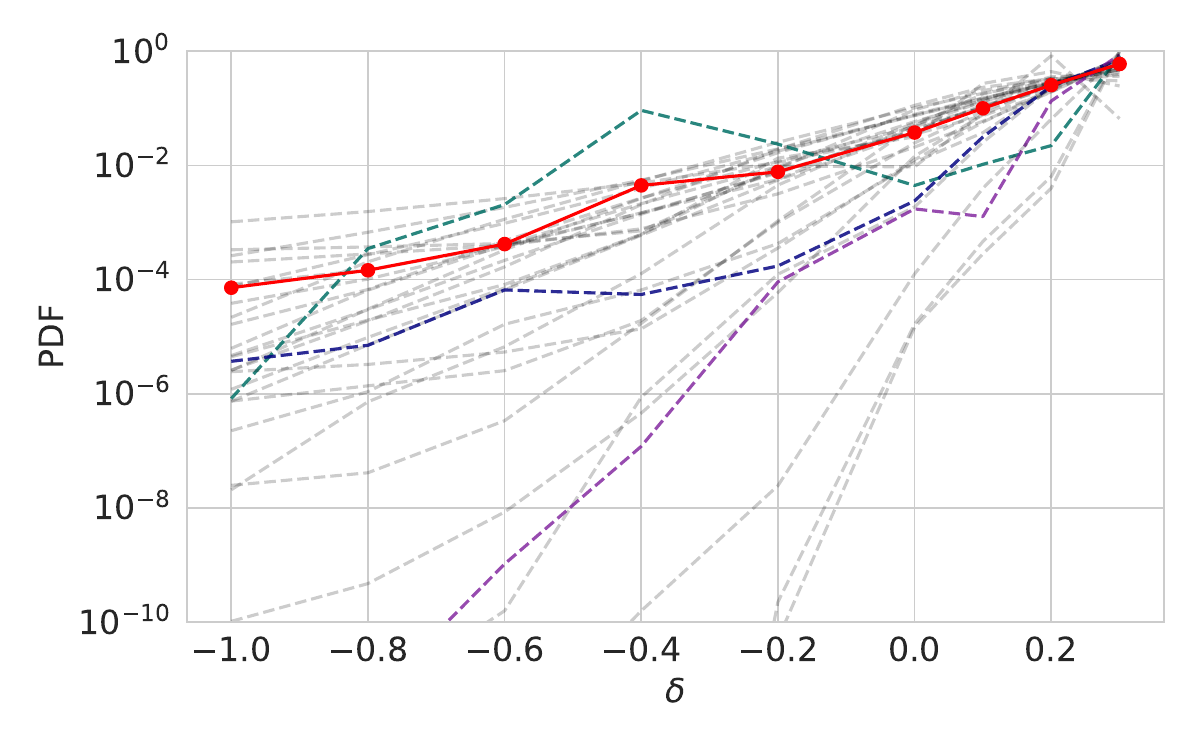}
    \caption{Probability Density Function (PDF) of $\delta$ for objects found to have $\delta>0$ and $\sigma_\delta < 0.15$. Black dashed lines represent the individual PDFs whereas the red filled line represents the average PDF. The light blue, dark blue and purple lines represent the PDFs for EGS-22851, EGS-10399 and COSMOS-31951 respectively.}
    \label{fig:delta_pdf}
\end{figure}

Given the effect that $\delta$ can have on $\rm \beta_{UV}$ (see Fig. \ref{fig:irx_buv}), we also reject any object with $\sigma_{\beta_{UV}} > 0.5$ to ensure that our subsample contains reliable spectra in the UV domain. Finally, we resample the $\delta$ grid to obtain $\Delta \delta = 0.2$ for $\delta<0$ and $\Delta \delta = 0.1$ for $\delta > 0$. We show this in Fig. \ref{fig:delta_pdf}.

The majority of objects do not show strong evidence for multi-modality. Some objects, mainly EGS-22851 ($z=5.43$), EGS-10399 ($z=4.82$) and COSMOS-31951 ($z=4.52$), appear to have a faint secondary peak for $\delta=-0.4$, $\delta=-0.6$ and $\delta=0.0$ respectively. The largest of these peaks, for EGS-22851, corresponds to a measured UV slope of $\beta = -1.25 \pm 0.29$, suggesting that this is most likely a poorly constrained fit. Moreover, at higher values of $\delta$, the distributions become increasingly peaked around $\delta = 0.3$, which may indicate that their true value lies somewhere beyond our grid's upper limit. Among the largest slopes ($\delta > 0.295$), five out of seven objects still show blue UV slopes ($\rm \beta_{UV} < -2.1$), with one object, EGS-6691, being measured at $\beta=-2.68 \pm 0.05$, suggesting a flat but non-negligible attenuation law.

\subsection{Presence of GELDAs}
\label{gelda}

\begin{figure}[!h]
    \centering
    \includegraphics[width=\hsize]{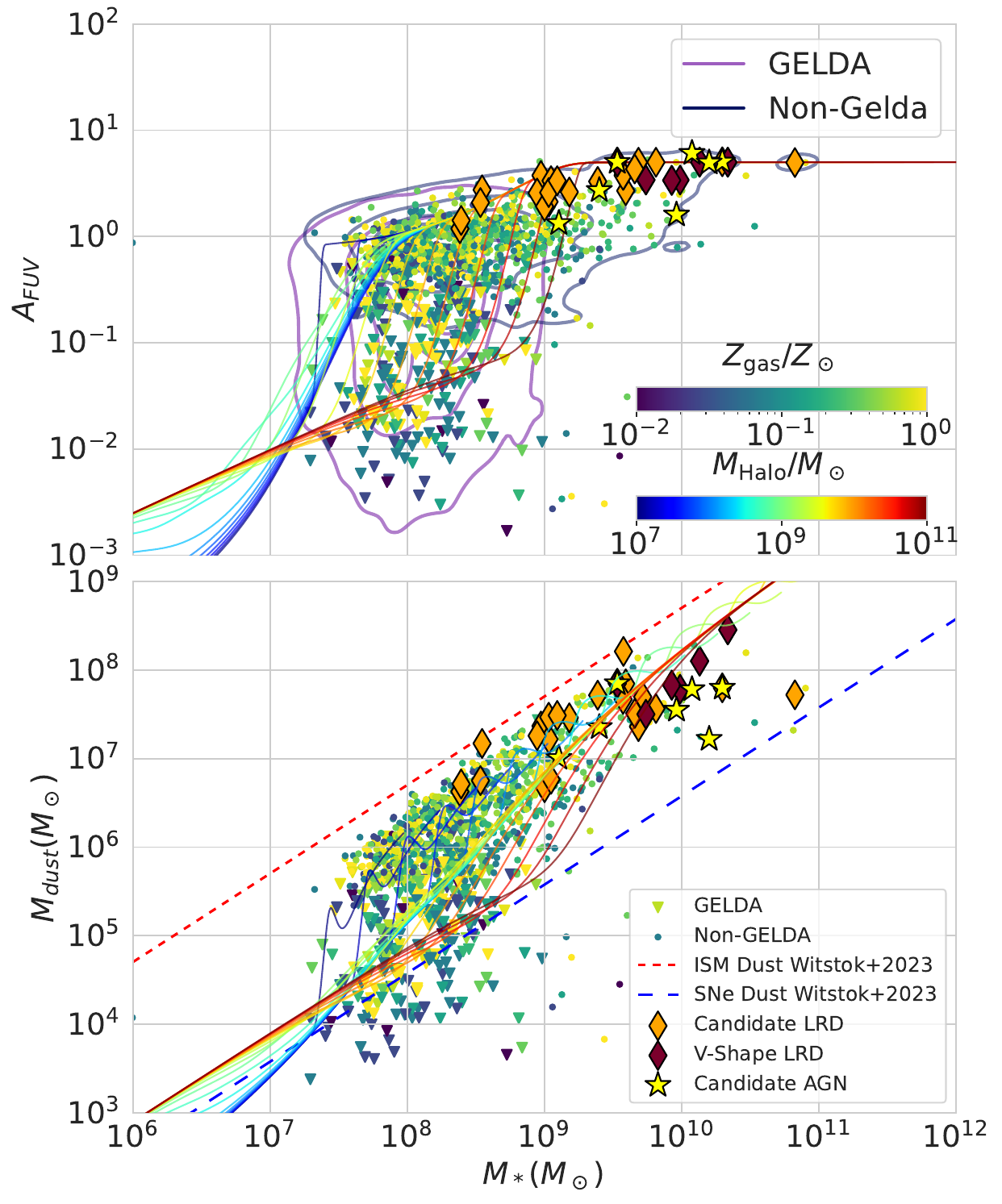}
    \caption{
    Scatter plot of FUV attenuation and dust mass versus stellar mass. Each point is color coded by its best fit gas metallicity in solar units, GELDAs are plotted as triangles while non-GELDAs as circles. Exotic objects are color coded the same as in Fig. \ref{fig:main_sequence}. We superimpose models from \citet[][]{Burgarella2026}, color coded by the halo mass.
    \textbf{TOP} : $\rm A_\mathrm{FUV} - M_*$ diagram used for determining GELDAs. Taking into account uncertainties, we show the Kernel Density Estimator (KDE) plots for both populations in purple and dark blue respectively.
    \textbf{BOTTOM} : $\rm M_\mathrm{dust} - M_*$ diagram. We show the 2 dust formation channels as a red dashed line for ISM grown dust and a blue dashed line for reverse shock supernova grown dust, taken from \citet[][]{Witstok2023b}.}
    \label{fig:GELDA}
\end{figure}

Defined by \citet[][]{Burgarella2025,Burgarella2026}, Galaxies with Extremely Low Dust Attenuation (GELDAs) are objects theorized to lie in a transition phase between dust produced by massive star supernovae and dust grown in the ISM. Due to the supernova reverse-shock on the ISM, most small dust grains end up destroyed, leaving mainly large dust grains, therefore yielding a flatter extinction law \cite[][]{Hirashita2021}. Once the galaxy reaches a gas metallicity of around $Z \sim 0.1 Z_\odot$, ISM-grown dust becomes the dominant dust population, allowing steeper extinction slopes, mainly influenced by the smallest grains. Using \citet[][]{Burgarella2025} original criteria for GELDAs, we select objects with $A_\mathrm{FUV} -2\sigma_{A_\mathrm{FUV}} < 0$ and $M_* < 10^9 M_\odot$, as a proxy for this metallicity threshold. We show this in the top panel of Figure \ref{fig:GELDA}.

This transition can be observed in our high-z sample in the bottom panel of Figure \ref{fig:GELDA}. Most GELDAs lie along the SN dust channel, with some overlapping non-GELDAs in the transitional region, while most non-GELDAs lie just below the ISM grown dust channel. This slight difference could be explained by the assumption of \citet[][]{Witstok2023b} that ISM dust growth is 100\% efficient, by our poorly constrained dust emission priors, and by our assumed SFH. Since attenuation traces the dust mass, we also expect to see a similar transition with $A_\mathrm{FUV}$. Using the models of \citet[][]{Burgarella2026b}, we show this transition for different halo masses. The scatter from low to high $A_\mathrm{FUV}$ mainly stems from the different halo masses of the galaxies, with most of our objects lying between $\rm 10^{8}-10^{9} M_\odot$.

\begin{figure}[!h]
    \centering
    \includegraphics[width=\hsize]{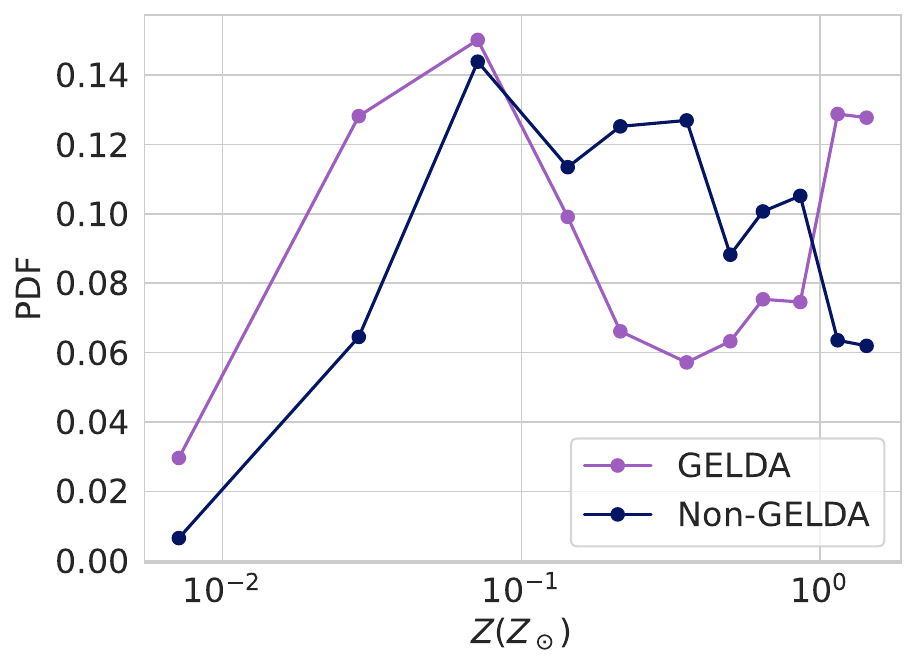}
    \caption{Average posterior probability distribution of the gas metallicity for both GELDAs and non-GELDAs.}
    \label{fig:Z_PDF}
\end{figure}

However, contrary to the hypothesis of \citet[][]{Burgarella2025} that this transition occurs around $Z \sim 0.1 Z_\odot$, we find no immediate difference between the metallicity distributions of GELDAs and Non-GELDAs. This apparent lack of difference likely results from degeneracies in our metallicity estimates. Using CIGALE's built-in mocks, we find that we can recover $\rm Z_{gas}$ with an accuracy of $32 \pm 3\%$, derived from a Monte Carlo estimation of the Pearson correlation coefficient between the measured $\rm Z_{gas}$ values and those of the mock observations. 

From the probability distribution functions of $\rm Z_{gas}$ in Figure \ref{fig:Z_PDF}, the lower metallicity regime ($\rm Z <  0.1Z_\odot$) is mainly dominated by GELDAs. However, GELDAs exhibit a clear bimodal distribution, with peaks at both high and low metallicities. This may arise from the double-valued nature of strong-line ratios, such as $\rm R_{23} = \left( [OIII]\lambda5007,4959 + [OII]\lambda 3726,3729 \right) / H\beta$, where a low value of $\rm [OII]$ (e.g. an undetected line as described in Section \ref{line_emission}) leads to a lower $\rm R_{23}$ and therefore admits either a low or high-metallicity solution \citep[][]{Sanders2024}. 

Using LiMe, we find that $\rm [OII]$ is reliably detected (SNR > 2) in 31\% of the objects. For GELDAs, this detection rate decreases to 15\% compared to 39\% for non-GELDAs. However, $\rm [OIII]\lambda5007\AA$ is detected at the same SNR threshold in 80\% and 93\% of GELDAs and Non-GELDAs, respectively. This suggests that the intermediate-to-high metallicities inferred for GELDAs may result from the bimodality of the $\rm Z_{gas}$ solutions, driven by the lack of detectable $\rm [OII]$ emission. Given that solar-like metallicities are unlikely at these redshifts, the actual metallicities of GELDAs may instead lie closer to $\rm 0.1,Z_\odot$, as predicted by \citet{Burgarella2025}. Further observations at higher spectral resolution are needed to definitely lift this degeneracy.

\begin{figure}[!h]
    \centering
    \includegraphics[width=\hsize]{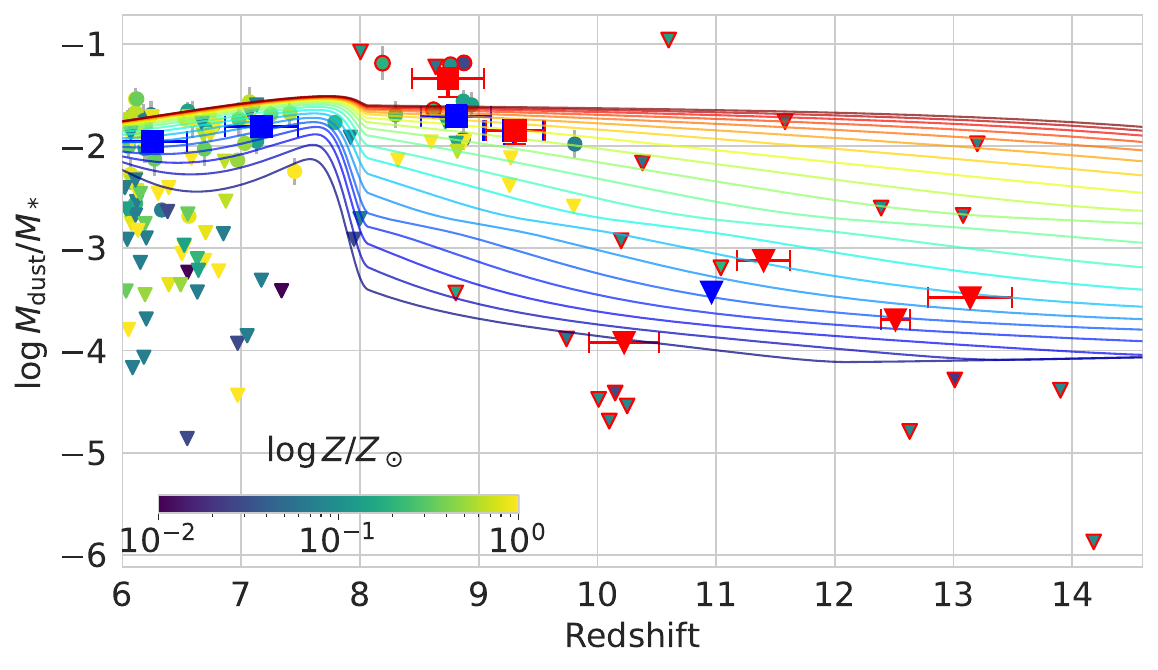}
    \caption{Evolution of $\rm M_{dust} / M_*$ with redshift. Objects with $\rm SNR = M_{dust}/\sigma_{M_{dust}} < 3$ are treated as upper limits and set to $\rm y_{lim} = 3 \sqrt{ (\sigma_{M_*}/M_*)^2 + (\sigma_{M_{dust}}/M_{dust})^2}$ (through propagation of uncertainty), shown as triangles. Detections are shown as dots with gray bars indicating their uncertainty. Each object is color coded by its best fit gas metallicity in solar units. The same models as in Fig. \ref{fig:GELDA} are shown on top of the scatters. High redshift objects taken from \citet[][]{Burgarella2026b} are plotted with red contours. The blue squares represent the average values within a bin of $\Delta z = 1$, taking into account detection uncertainties and upper limits. When no detection exists within the bin, the point is instead a triangle set to the median value of the binned upper limits. Blue points use our dataset which doesn't exceed $z>11$ whereas red points take into account the higher redshift \citet[][]{Burgarella2026b} data. The horizontal position and error are set to the mean and standard deviation of redshifts within the bin.}
    \label{fig:GELDA_z}
\end{figure}

Looking at the evolution of dust mass with redshift, we begin seeing traces of a break above redshift 10 (blue markers in Fig. \ref{fig:GELDA_z}). Adding high redshift measurements fitted by \citet[][]{Burgarella2026b} makes this break clearer (red markers in Fig. \ref{fig:GELDA_z}). When superimposing the halo-mass dependent models of \citet[][]{Burgarella2026b}, we find that this break is expected regardless of halo mass, although at a lower redshift of around 7 to 8. This break traces the transition between SN-produced dust and ISM-grown dust and is coherent with results from \citet[][]{Burgarella2026b}.

\section{Discussion}
\label{discussion}

\subsection{The Evolution of Dust Attenuation in the First Billion Years}

\begin{figure}[!h]
    \centering
    \includegraphics[width=\hsize]{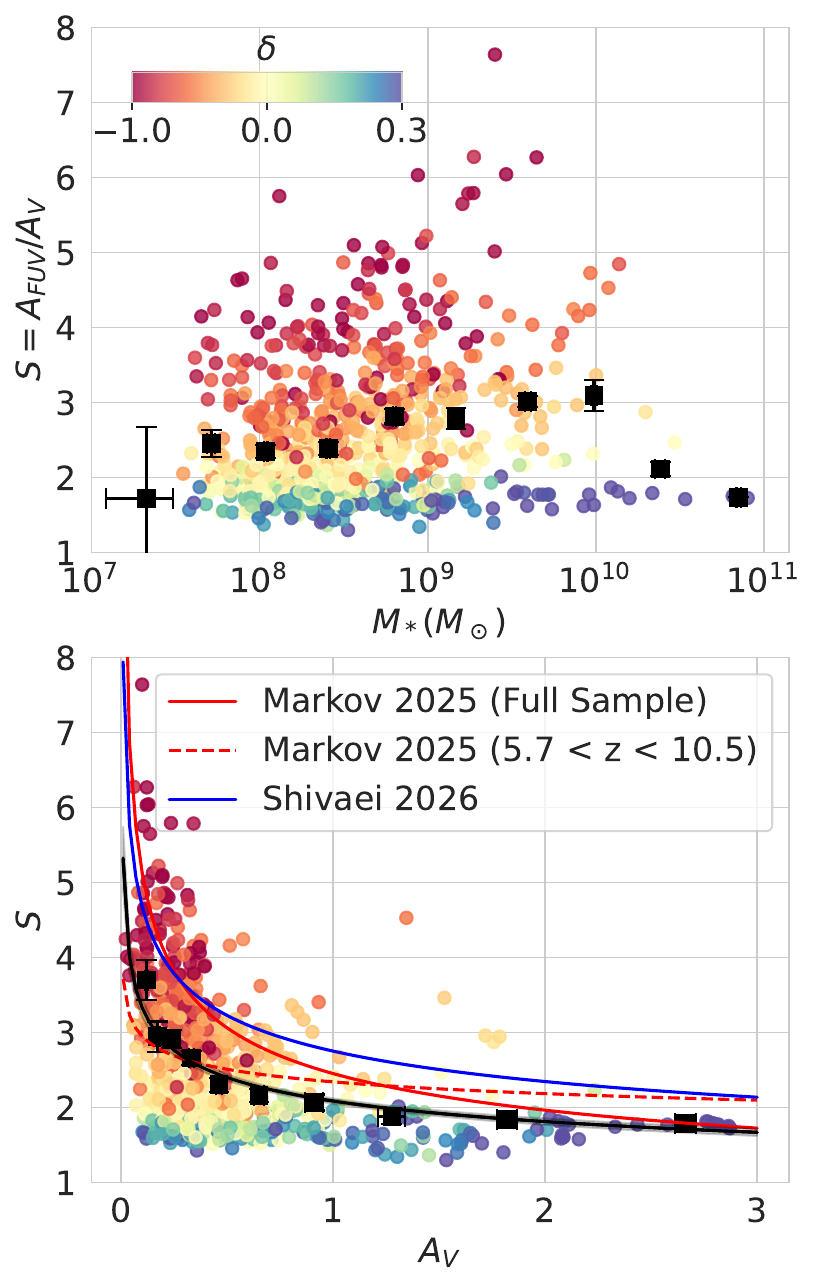}
    \caption{Comparisons of the attenuation slope with the stellar mass and the V-Bessel-band attenuation. Each point is color coded by $\delta$. Black squares represent the Monte Carlo average within bins of equal lengths for $\rm M_*$ and $\rm A_V$. The solid and dashed red lines represent the relations found by \citet[][]{Markov2025b} for their full sample and $\rm 5.7 < z < 10.5$ respectively. The blue line represents the relation found by \citet[][]{Shivaei2026}. The black line is the log-linear best fit using the bin-averaged values.}
    \label{fig:slope_av}
\end{figure}

Our analysis of the early Universe suggests that the average galaxy attenuation curve gets flatter with redshift (Fig. \ref{fig:attenuation_with_time}). However, galaxies with steeper than Calzetti attenuation curves still exist at intermediate and high redshift, even though the absence of efficient ISM dust growth should limit the steepest attainable slope. This discrepancy could result from galaxy geometries \cite[inclination, ISM distribution][]{Shivaei2026}. Appendix D of \citet[][]{Burgarella2026} showed that a flat extinction curve could still yield steep attenuation laws, depending on dust-star geometry. Moreover, \citet{Shivaei2026} found that between redshifts 1 and 9, the attenuation slopes strongly correlate with optical attenuation $\rm A_V$, with higher $\rm A_V$ corresponding to flatter slopes. They attribute this relation to the higher dust content and more mixed dust-star geometry, which allows UV photons to scatter back into the line of sight. A similar anti-correlation between the stellar mass and the slope has been found, although their work shows that this mainly stems from the relation between stellar mass and $\rm A_V$. These correlations also appear at lower redshifts, such as in \citet[][]{Salim2018} ($0.01 < z < 0.3$) or \citet[][]{LoFaro2017} ($z \sim 2$).

Figure \ref{fig:slope_av} shows a similar relation between the slope proxy $\rm S = A_{FUV}/A_V$ and $\rm A_V$, with $\rm \log S = (-0.20\pm0.02) \log A_V + (0.320 \pm 0.007)$ when using the Monte Carlo averaged $\rm A_V$ in bins of equal lengths. We mask objects with $\sigma_\delta > 0.4$ to exclude objects where the $\delta$ posterior is poorly constrained, as this would bias the inferred value towards the mean of the prior. However, we find a positive correlation between the slope and the stellar mass for $\rm 10^7 < M_*(M_\odot) < 10^{10}$. Only for the most massive galaxies ($\rm M_* > 10^{10} M_\odot$) does the average slope decrease sharply. This may result from a combination of selection effects and limited statistics, especially in the $\rm S \in [6,10]$, $\rm M_* \in [10^8 M_\odot,10^9 M_\odot]$ region, which is less populated in our sample compared to \citet[][]{Shivaei2026}, despite their redshift coverage ($1<z<9)$ overlapping ours. Using the CAPERS dataset at $z>3.5$, \citet[][]{Chworowsky2026} find similar results at high stellar masses, where massive galaxies ($\rm M_* > 10^{10}M_\odot$) have on average shallower attenuation laws.

What physical changes within early galaxies could drive this evolution in the average attenuation law? First, a selection bias cannot be ruled out. Around 90.5\% of CAPERS sources were selected based on their photometric redshift and apparent magnitude, where higher redshift sources were given exponentially more weight. The remaining 9.5\% were mostly very high redshift candidates or other objects considered of interest by different members of the team. Moreover, some sources were observed multiple times, while not every galaxy was observed using all available instruments and filters. EGS, for instance, lacks NIRCam photometry in about 8\% of our high-z sample, thus relying on other instruments instead (see Section \ref{data}). These heterogeneous observational conditions make a comprehensive completeness assessment challenging, especially in the case of attenuation laws, and is will thus be left outside the scope of this paper. It is therefore possible that the steepest attenuation slopes at high redshift are underrepresented because their UV flux gets strongly absorbed. However, this is unlikely to be the sole explanation, as other similar works, complete or incomplete alike, report similar results \cite[][]{Shivaei2026,Markov2025}. 

As discussed in Sections \ref{introduction} and \ref{gelda}, the two remaining scenarios are dust-star geometry versus a change in dust composition. Other similar studies attribute the flattening of dust attenuation to a combination of both effects : \citet[][]{Markov2025, Markov2025b} suggests that large grains produced by supernova ejecta are responsible for the flatter attenuation curves, while the smaller grains get destroyed by the strong radiation fields associated with the higher fraction of younger stars and elevated $\rm sSFR$ in the early Universe. \citet[][]{Shivaei2026} arrives to the conclusion that low ISM metallicity and supernova-driven dust formation skews the dust towards higher sizes, leaving the dust-star geometry as a possible explanation for the apparent universality of the $\rm A_V$ - slope relation. \citet[][]{Matsumoto2026} underlines the interplay between dust populations and scattering induced by dust-star geometry in shaping the observed attenuation law. Combined with galaxy inclination, which changes the amount of dust along the line of sight, these effects can produce substantial variations in the observed attenuation law. They find that the dust extinction law is shallow during the first $t \sim \rm 500 Myr$, owing to an underlying lack of small dust grains, while dust extinction increasingly shapes the attenuation law at early epochs, further flattening it. 

Finally, \citet[][]{Burgarella2025, Burgarella2026} argue that reproducing the observed dust masses and UV attenuation requires an intrinsically low UV opacity, independently of the assumed geometry. Such an extinction law fits well within a supernova-driven dust formation framework, where small grains are preferentially destroyed by the supernova reverse-shock, leaving a population dominated by large grains.

Following the two dust populations model, SN-dust could appear within an extremely short timescale after the formation of the first stars. According to \citet[][]{Bianchi2007}, it takes $\rm 40-80 \times 10^3 yr$ for the reverse shock to destroy the majority of the smaller grains, implying that a large-grain-dominated population could emerge within a few million years. Small ISM-grown grains, however, take up to $\rm t \sim 1 Gyr$ to form in the low metallicity conditions of the early Universe \cite[][]{Galliano2021} (although this timescale can decrease substantially to $\rm t \sim 50 Myr$ in a solar-metallicity galaxy). Galaxies dominated by these large grains could therefore correspond to the GELDAs identified in our sample. This is consistent with Fig. \ref{fig:attenuation_with_time} : a slow evolution from MW-like attenuation at $\rm t \sim 600 Myr$ ($z \sim 8$) to a SMC-like attenuation at $\rm t \sim 1600 Myr$ ($z \sim 4$). Figure \ref{fig:GELDA_z} confirms that this transition from SN to ISM dust should happen above $z\sim 8$ (although we find it at a slighly higher redshift of $\sim 10$). This break has already been observed in other ALMA-confirmed works \cite[][]{Osman2026}. Figure \ref{fig:attenuation_with_time} also shows that most GELDAs have, on average, MW-like attenuation slopes.

This explanation is not necessarily incompatible with a rapid emergence of dusty galaxies. Objects such as A1689-zD1 and others identified in \citet[][]{Heintz2026} are dusty and massive enough to lie on the ISM-grown dust sequence, due to their unusually high metallicity ($\rm Z \sim 0.6 Z_\odot$). However, the measured dust-to-metals ratio ($\rm DTM = 0.062$) is unusually low for such galaxies, more consistent with GELDAs ($\rm DTM \sim 0.08$) than non-GELDAs ($\rm DTM \sim 0.654$), which would place this object on the SN-grown dust sequence instead \cite[][]{Burgarella2025}. 

We do however emphasize that our dust masses remain purely estimations based on dust attenuation and assuming \citet[][]{Burgarella2025}-consistent dust models. It is likely that the real dust masses were underestimated, as infrared fluxes have been shown to be systematically underestimated by UV-optical attenuation by a factor of 3 up to 1 dex \cite[][]{Casey2026}.

Overall, the observations are consistent with, and in favor of, a large-grain interpretation, but do not yet uniquely distinguish grain physics from dust-star geometry. 

\subsection{The Breakdown of the IRX-$\rm \beta_{UV}$ Relation at High Redshift}
\label{irx_beta}

% UPDATE
% Needs updating when a new run is done
\begin{figure}[!h]
    \centering
    \includegraphics[width=\hsize]{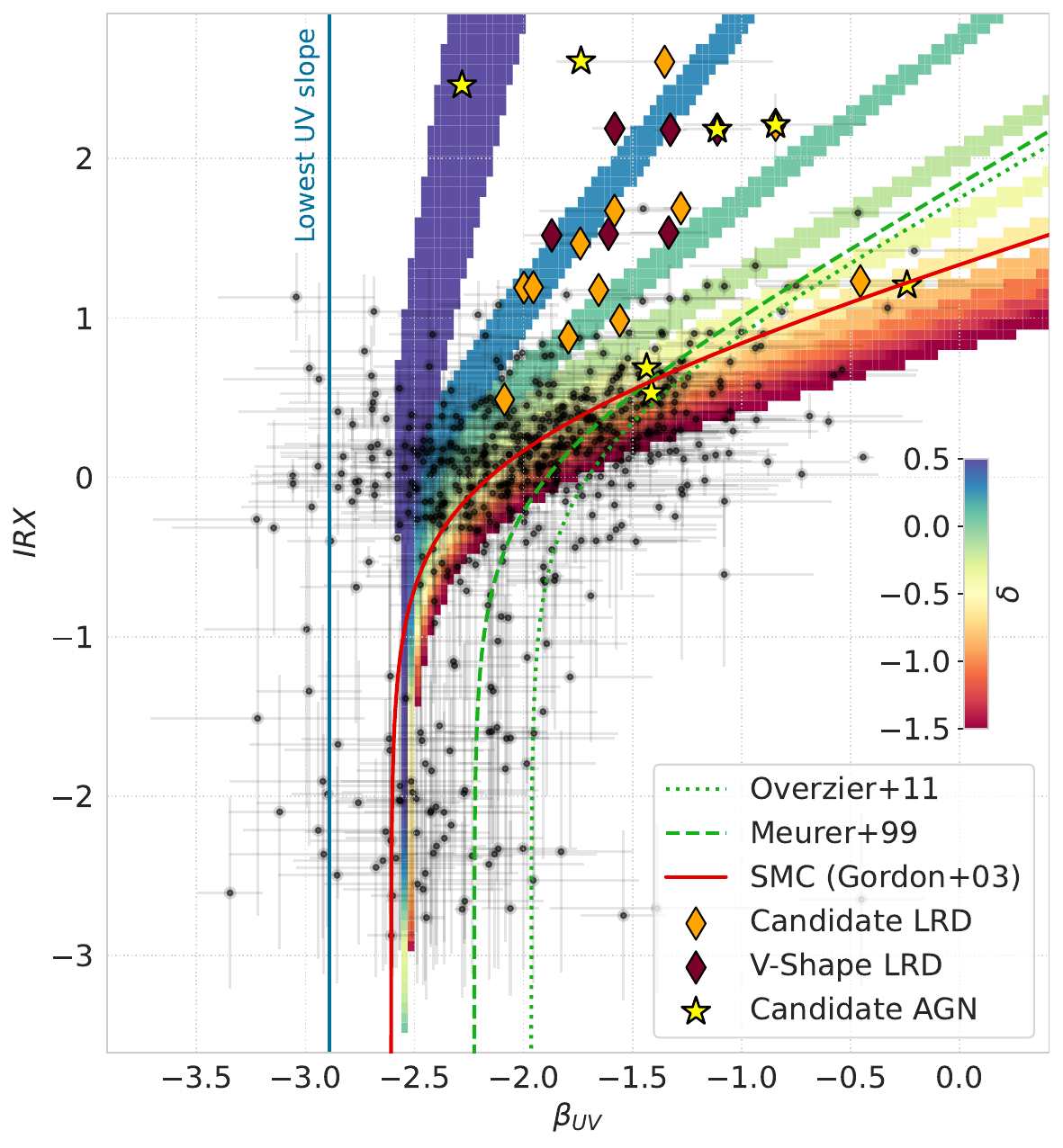}
    \caption{Infrared Excess - UV Slope diagram. The black dots represent the IRX (predicted assuming CIGALE's energy balance) and $\rm \beta_{UV}$ (spectroscopically measured, objects with $\sigma_{\beta}>0.5$ were discarded) for the CAPERS galaxies, with uncertainties represented as black transparent bars. The discontinued and dotted green lines represent the relations found by \citet[][]{Overzier2011} and \citet[][]{Meurer1999} respectively (MW-like, $\delta \sim 0$), whereas the red line represents the relation for a SMC attenuation law \cite[][]{Gordon2003}. The blue vertical line represents the bluest UV slope ($\rm \beta_{UV}=-2.89$) measurable with CIGALE at our current priors. The colored grid cells represent the $\rm IRX-\beta_{UV}$ relation and its scatter at a given $\delta$ (color coded) obtained through models generated by CIGALE. LRDs and AGNs are shown with the same symbols used in Fig. \ref{fig:main_sequence}.}
     \label{fig:irx_buv}
\end{figure}

Infrared excess (IRX), as was first defined in \citet[][]{Meurer1999}, measures the ratio of UV to IR luminosity :

\begin{equation}
    \label{eq:IRX}
        \rm IRX = L_{IR} / L_{UV} = \log (\alpha (10^{A_{FUV}/2.5} - 1))
\end{equation}

\noindent
where $\alpha$, defined as the ratio of the UV to IR bolometric corrections, shows a small dependence on $\delta$ from our mock models, and $\rm A_{FUV}$ is the attenuation measured in the GALEX FUV filter. Defining $\rm F_\lambda \propto \lambda^\beta$ and $\rm F^0_\lambda \propto \lambda^{\beta_0}$ the unattenuated UV slope, we derive

\begin{equation}
    \rm \dfrac{\beta - \beta_0}{0.4} = -\diff{A_\lambda}{\log\lambda}
\end{equation}

Thus $\rm A_{FUV}= (\beta-\beta_0) \times C(\delta,E(B-V))$ which, plugged into Eq. \ref{eq:IRX}, yields :

\begin{equation}
    IRX = \log \left( \alpha \times \left(10^{\dfrac{(\beta-\beta_0)  C(\delta)}{2.5}} - 1 \right) \right)
\end{equation}

Here, $\rm C$ is mainly dependent on $\delta$ and can be approximated by $\rm C = \delta_0 + \delta$, $\delta_0$ being the powerlaw approximation of the Calzetti attenuation law, meaning that within the $\rm IRX - \beta_{UV}$ space, $\beta_0$ controls the vertical asymptote while $\delta$ controls the asymptotic slope.

Infrared excess to UV slope relations have often been used in order to estimate infrared flux when no direct measurements are available. Here, we try to understand if the usual low redshift relations could still apply in the higher redshift universe.

Using CIGALE, we generate 2,000,000 model mocks of IRX and $\rm \beta_{UV}$ values, varying both nebular and stellar $\rm E(B-V)$ and $\delta$. We assumed a singular SFH, set to the average SFH of the dataset. The infrared excess of our data is computed as $\rm IRX = L_{dust} / L_{FUV} =  L_{attenuation} / L_{FUV}$, assuming CIGALE's energy balance. Here, IRX is a prediction made from CIGALE models, as we have no actual restframe IR emission measurements from our data.

We show in Fig. \ref{fig:irx_buv} the measured UV slope and the CIGALE predictions for IRX, as well as our mock models generated by CIGALE, color coded by $\delta$. As we assumed a single SFH for our mocks, any scatter in $\beta_0$ will not show up. This explains the large scatter for the measured UV slopes, even at low values of IRX. Most AGNs and LRDs show a higher infrared excess for slopes which remain blue, landing them onto the grayer ($\delta > 0$) attenuation laws. This is expected, since the V-shape seen in LRDs is believed to emerge from an AGN component \cite[][]{Inayoshi2025}, not included in our analysis, combined with a dense star forming cluster \cite[][]{Baggen2026}. 

For the bluest galaxies, a large fraction could still show a high infrared excess, up to $\rm IRX \sim 0-1$. This could indicate that these objects, although too blue to suggest significant attenuation according to local Universe $\rm \beta-IRX$ relations, would still experience measurable dust attenuation. The blue slopes then stem from a high value of $\delta$, corresponding to a grayer attenuation curve. In the case of a flat attenuation law, the UV slope would no longer serve as a reliable tracer of dust attenuation. Only a direct measurement of the dust re-emission from the mid-to-far-infrared could lift the $\delta-\beta$ degeneracy, which is outside the scope of this paper but projected for future works.\\

Thus, due to a combination of effects, it may be that the usual, low-redshift IRX-beta UV relations do not hold at high redshift. First, intrinsic and observed UV slopes tend to get bluer on average with increasing redshift (see Section \ref{uv_slope}), shifting the relation towards lower $\beta$ values in the IRX-$\rm \beta_{UV}$ plane. Furthermore, several physical properties affect the intrinsic UV-slope, such as gas metallicity, density, Lyman escape fraction and the assumed SFH and IMF, introducing additional scatter around the vertical asymptote of the relation. Finally, as attenuation curves get flatter in the early Universe, the IRX-$\rm \beta_{UV}$ relation steepens. For the grayest laws, the relation becomes nearly vertical, meaning that a UV slope measurement alone is no longer sufficient to precisely constrain the amount of dust attenuation. At $\rm \beta_{UV} = -2$, infrared excesses can be underestimated by up to $2.8 \; \rm dex$ when assuming a Calzetti ($\delta =0$) relation instead of a gray ($\delta = 0.5$) relation. This difference can increase to $3.2 \; \rm dex$ when assuming an SMC ($\delta = -0.4$) relation. Other properties, such as galaxy inclination, also introduce some scatter within the relation \cite[][]{Liang2021}, but further studying these effects at high redshift is outside the scope of this work.

At intermediate redshift ($\rm 2 < z < 6$), it has been shown that the slope of the IRX-$\rm \beta_{UV}$ relation is driven less by the total dust content than by dust-star geometry \cite[][]{Liang2021}. At equal dust masses, galaxies in which dust is more compact (such as actively star bursting galaxies) show a higher IRX compared to galaxies with more dispersed dust, up to an order of magnitude. Other geometric effects, such as a patchy dust screens or dust turbulence, can likewise produce higher IRX values while maintaining relatively blue UV slopes \cite[][]{Popping2017}. 

Finally, as stated earlier, since restframe infrared fluxes were not included in our fitting process, it is important to remember that the IRX values shown in Fig. \ref{fig:irx_buv} are predictions based on CIGALE's modelling of dust attenuation in the UV and optical rather than directly constrained by IR observations.

%\subsection{GELDAs and the Onset of Interstellar Dust Growth}

%As discussed earlier, Galaxies with Extremely Low Dust Attenuations

\section{Conclusion}
\label{conclusion}

In this paper, we investigated the evolution of the dust attenuation in high redshift galaxies, from z = 4 to z = 11, using the CAPERS dataset. Our sample of approximately 1100 galaxies across three different fields shows a large diversity of attenuation laws, ranging from steep, SMC-like, to flatter than the MW-like law. We show that despite this large scatter in attenuation slopes, the average galaxy attenuation law becomes flatter with increasing redshift. Although a flat attenuation slope could be explained by geometric effects, such as the dust-free channels presented in the \textit{Attenuation Free} \citet[][]{Ferrara2025} model, our results seem more in agreement with the \textit{Stardust} \citet[][]{Burgarella2025} model, in which such a flattening is best explained by an abundance of large dust grains amongst the dust population.

Our main results are described as follows : 

\begin{enumerate}
    \item Both measured and intrinsic UV slopes become bluer with redshift, pointing towards lower dust attenuation, higher star formation stochasticity and burstiness and more young and massive stars in the early Universe. Our results are in accordance with other similar results from other surveys. 
    
    \item At higher redshifts, the usual low-redshift $\rm \beta_{UV} - IRX$ relations could no longer fully encapsulate the full diversity of attenuation laws. As shown in more in-depth works such as \citet[][]{Liang2021}, much of the scatter stems from the intrinsic UV slope $\beta_0$ and thus by extension, the SFH, IMF and metallicities. As attenuation laws get flatter, a single UV slope measurement could no longer be enough to accurately estimate the IRX or the FUV attenuation.

    \item Both the nebular and the stellar components show evidence for an average flattening of the attenuation laws in the early Universe, going from SMC-like at $z \sim 4$ up to MW-like around $z \sim 7$. Since we still detect non-negligible attenuation at these redshifts, this is consistent with the \textit{Stardust} model \cite[][]{Burgarella2025, Burgarella2026}, consisting of mainly large ($\rm a \gtrsim 0.1 µm$, $\rm a$ the grain radius) grains graying the extinction law.

    \item We identify a substantial subset of 29 objects with very flat attenuation slopes. For almost all of them, the posterior distribution of the attenuation slope shows no degeneracies, weighing in favor of these laws being flat. This would need to be confirmed with further observations of the dust emission in the FIR.

    \item We detect a large population of Galaxies with Extremely Low Dust Attenuation \cite[GELDAs,][]{Burgarella2025}. We confirm the existence of a transition from SN-driven to ISM-driven dust formation around $\rm M_* \sim 10^{8-9}$, in accordance with Burgarella's models. This transition also appears, although less clearly, around $\rm z \sim 9-10$, in slight disagreement with the predicted $\rm z \sim 7-8$ break. It remains unclear if these transitions are caused by a change in metallicity around $Z \sim 0.1 Z_\odot$, as is predicted in \citet[][]{Burgarella2026}.
\end{enumerate}

In conclusion, our results suggest that as the first massive stars explode as supernovae, they both produce and destroy dust, leaving mainly large grains. Consequently, the early Universe appears to contain a substantial fraction of galaxies with flat attenuation laws, sometimes grayer than the usual starburst \citet[][]{Calzetti2000} MW-like law. To fully distinguish the effects of dust-to-star geometry from dust size distribution, we would need further observations of these objects in the restframe FIR.

Further work is needed in order to fully understand the evolution of dust attenuation in the early Universe. Obtaining direct far-infrared constraints with ALMA could distinguish dusty galaxies with a flat attenuation law from galaxies with little to no dust, while also enabling the study of dust distribution within these galaxies, in order to reduce degeneracies between the \textit{stardust} and the \textit{attenuation free} models. Additionally, the higher wavelength coverage of MIRI could enable the study of UV dust attenuation at higher redshifts, including the Balmer decrement above $z \sim 9$. Future instruments such as PRIMA could also allow the properties of these dust grains to be further constrained. Finally, higher resolution spectroscopy is necessary to improve the gas metallicity measurements by resolving the $\rm [OII]\lambda3726,3729$ and $\rm [OIII]\lambda4363$ from nearby features.

\begin{acknowledgements}
I thank the Centre National d’Etudes Spatiales (CNES) for their financial support.
L. Y. A. Yung acknowledges support from the Taiwanese Ministry of Education (MoE) Yushan Fellowship (MOE-115-YSFMS-0002-005-P1).
\end{acknowledgements}

% for the bibliography, at the end
\bibliographystyle{Template/bibtex/aa} % style aa.bst
\bibliography{ref} % your references Yourfile.bib

\appendix

\section{CIGALE Prior}

We show in Table \ref{tab:pcigale} the prior used of CIGALE.

\begin{table*}[!h]
\centering
\caption{Input parameter values as transcribed from the \textit{pcigale.ini} file.}
\label{tab:pcigale}

\begin{center}
    \small
    \begin{tabularx}{\textwidth}{XXX}
        \hline
        Parameter & Symbol & Values \\
        
        \hline
            \textbf{SFH : Delayed SFH with optional exponential burst} & & \\
        \hline
        
        e-folding time of the main stellar population model & $\tau_{\mathrm{main}} (\mathrm{Myr})$ & 1000, 500, 100 \\
        
        Age of the main stellar population in the galaxy & $\mathrm{age}_{\mathrm{main}} (\mathrm{Myr})$ & 1400, 700, 300, 200, 100 \\
        
        e-folding time of the late starburst population model & $\tau_{\mathrm{burst}} (\mathrm{Myr})$ & 10000 \\
        
        Age of the late burst & $age_{\mathrm{burst}} (\mathrm{Myr})$ & 10, 50 \\
        
        Mass fraction of the late burst population & $f_{\mathrm{burst}}$ & 0.0, 0.1 \\
        
        \hline
            \textbf{SSP : \cite{BruzualCharlot2003}} & & \\
        \hline
        
        Initial Mass Function & IMF & Chabrier \\
        
        Metallicity & $Z_*$ & 0.0001, 0.004, 0.02 \\
        
        Age of the separation between the young and the old star populations& $\Delta \mathrm{age} (\mathrm{Myr})$ & 10 \\
        
        \hline
            \textbf{Nebular Emission} & & \\
        \hline
        
        Ionization parameter & $\log U$ & -4.0, -3.5, -3.0, -2.5, -2.0, -1.5, -1.0 \\
        
        Gas metallicity & $Z_{\mathrm{gas}}$ & 0.0001, 0.0004, 0.001, 0.002, 0.003, 0.005, 0.007, 0.009, 0.012, 0.016, 0.020 \\
        
        Electron density & $n_e (cm^{-3})$ & 1000 \\
        
        Fraction of Lyman continuum photons escaping the galaxy & $f_{\mathrm{esc}}$ & 0.0 \\
        
        Fraction of Lyman continuum photons absorbed by dust & $f_{\mathrm{dust}}$ & 0.0 \\
        
        Line width & $\Delta v (km/s)$ & 300 \\
        
        \hline
            \textbf{Attenuation Law : modified \cite{Calzetti2000}} & & \\
        \hline
        
        Color excess of the nebular lines light for both the young and old population & $E(B-V)_{l}$ & 0.0001, 0.001, 0.01, 0.05, 0.1, 0.15, 0.2, 0.25, 0.3, 0.4, 0.6, 0.8 \\
        
        Reduction factor to apply on $E(B-V)_l$ to compute the stellar continuum attenuation. & $E(B-V)_{\mathrm{factor}}$ & 0.3, 0.4, 0.6 \\

        Amplitude of the UV bump & $A_{UV \, \mathrm{bump}}$ & 0.0 \\
        
        Slope delta of the power law modifying the attenuation curve & $\delta$ & -1.0, -0.6, -0.3, 0.0, 0.3 \\

        Extinction law to use for attenuating the emission lines flux & & SMC \\

        Ratio of total to selective extinction, $A_V / E(B-V)$, for the extinction curve applied to emission lines & $R_V$ & 2.93 \\

        \hline
            \textbf{Dust Emission : \cite{Draine2014}} & & \\
        \hline

        Mass fraction of PAH & $q_\mathrm{PAH}$ & 0.47 \\

        Minimum radiation field & $U_\mathrm{min}$ & 17.0 \\

        Powerlaw slope $dU/dM \propto U^\alpha$ & $\alpha$ & 2.4 \\

        Fraction illuminated from $U_\mathrm{min}$ to $U_\mathrm{max}$ & $\gamma$ & 0.54 \\

        \hline
        
    \end{tabularx}
\end{center}

\end{table*}

\section{Spectroscopic Optical Slope}

\label{optical_slope}
\begin{table}[h]
    \centering
    \caption{Wavelength windows used to compute $\rm \beta_{opt}$ using the spectrum}
    \begin{center}
    \begin{tabular}{|c|c|}
    \hline
        Window & Wavelength Range (nm) \\ \hline
        1 & 415-430 \\ \hline
        2 & 440-465 \\ \hline
        3 & 525-570 \\ \hline
        4 & 605-630 \\ \hline
    \end{tabular}
    \end{center}
    \label{table:beta_opt}
\end{table}

\begin{figure}[h]
    \centering
    \includegraphics[width=\hsize]{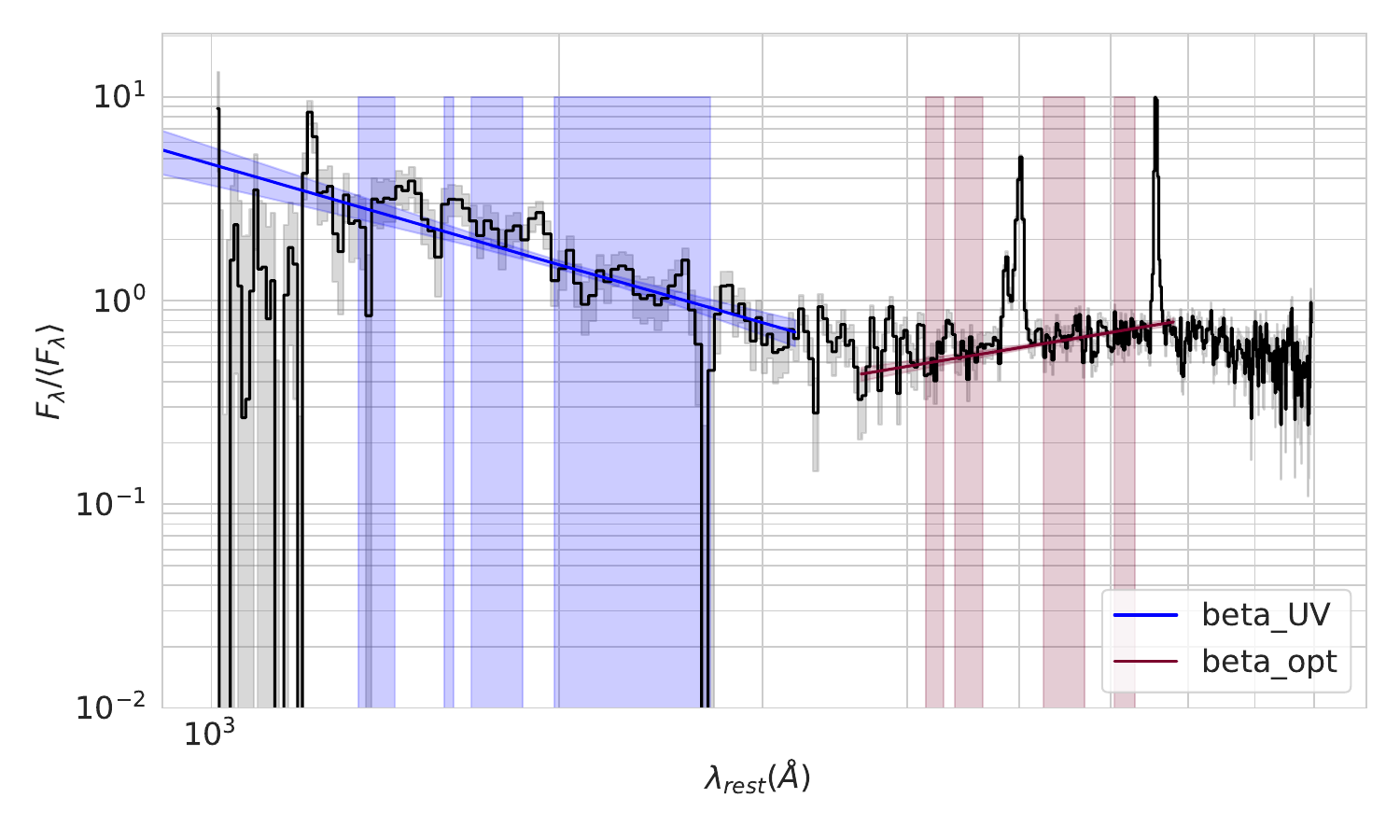}
    \caption{Example plot of the relative spectrum $F_\lambda / \left< F_\lambda \right>$ with respect to restframe wavelength for object CAPERS-COSMOS-9836 (see Table \ref{table:curious_objects}). The modified $\rm \beta_{UV}$ Calzetti windows are shown in blue whereas the $\rm \beta_{opt}$ windows defined in Table \ref{table:beta_opt} are shown in red. Similarly, both best fits slopes are shown in blue and red.}
    \label{fig:cosmos-9836}
\end{figure}

\section{Notable Objects}
\label{notable_objects}

We present here a list of objects of interest identified in our analysis, which may warrant further investigation in future works.

As described in Section \ref{sample_presentation}, a small subset of four galaxies shows $\mathrm{H}\alpha$ lines broad enough to be associated with broad-line AGNs. Since the low spectral resolution artificially broadens emission lines, we adopt a stringent criterion on the intrinsic line width, $\Delta v > 1500 \mathrm{km/s} + 3\sigma$, to ensure that the flagged galaxies most likely contain a broad component. This thus provides a lower limit on the number of AGNs in our sample.

Using our custom optical slope windows, we identify five objects with V-shaped SEDs. Their morphologies show that most are compact sources, with one of them, UDS-23419, even appearing point-like. These properties are consistent with these objects being Little Red Dots \cite[][]{Kocevski2025}.

Finally, we include four of the bluest objects in our dataset, with $\beta_{\mathrm{UV}} < -3$. One of them, EGS-67844, shows a UV slope of $-3.34 \pm 0.15$, more than $3 \sigma$ below $-2.89$, the bluest slope allowed by our current priors. Visually compact, this extreme UV slope could potentially be explained by the presence of massive stars due to a top-heavy IMF and a high Lyman-continuum photon escape fraction \cite[][]{MarquesChavez2026}. Our preliminary study of this object shows that a high Lyman escape fraction on its own is insufficient to explain such an extreme UV slope. Measuring the UV slope with the original \citet[][]{Calzetti1994} wavelength ranges instead of the \citet[][]{Saxena2024} results in a slightly redder but still extreme $\rm \beta_{UV} = -3.12 \pm 0.19$, $1.2 \sigma$ below CIGALE's lower limit. However, the presence of still visible, albeit faint, emission lines disfavors the high gas-to-star conversion or "naked ISM" scenario proposed by \cite[][]{MarquesChavez2026}. Of the remaining three objects, two also show signs of a flat attenuation law, although only one, EGS-16282, has an $\mathrm{H}\alpha/\mathrm{H}\beta$ ratio sufficiently high to support the presence of dust, despite its large uncertainty. Further investigation of these extremely blue objects will be presented in a forthcoming work.

\begin{table*}[t]
\centering
\caption{List of objects of interest (LRDs, Broad-Line AGNs, extremely blue objects) and their properties. For the Balmer decrement, if $\rm H\beta / \sigma_{H\beta} < 2$, we use $\rm 2 \sigma_{H\beta}$ as an upper-limit. Values are chosen as the median of a Monte Carlo sampling of $\rm H\alpha / H\beta$, with errors computed as the difference from the median to the 16th and 84th percentiles.}
\label{table:curious_objects}

\begin{center}
\begin{tabular}{lllllll}
\toprule
 & $z$ & $M_{\mathrm{FUV}}$ & $\beta_{\mathrm{UV}}$ & $\beta_{\mathrm{opt}}$ & LRD V-Shape & Broad $\mathrm{H}\alpha$ AGN \\
ID &  &  &  &  &  &  \\
\midrule
UDS-23982 & $4.08$ & $-20.78 \pm 0.01$ & $-1.43 \pm 0.04$ & $-1.46 \pm 0.03$ &  & $\checkmark$ \\
EGS-16282 & $4.3$ & $-18.57 \pm 0.05$ & $-3.1 \pm 0.2$ & $-2.7 \pm 0.8$ &  &  \\
COSMOS-18263 & $4.39$ & $-18.44 \pm 0.05$ & $-1.3 \pm 0.2$ & $0.8 \pm 0.2$ & $\checkmark$ &  \\
UDS-14832 & $4.45$ & $-19.85 \pm 0.03$ & $-1.4 \pm 0.1$ & $-1.9 \pm 0.2$ &  & $\checkmark$ \\
EGS-19300 & $4.54$ & $-18.08 \pm 0.04$ & $-1.1 \pm 0.2$ & $1.0 \pm 0.1$ & $\checkmark$ & $\checkmark$ \\
UDS-4854 & $4.55$ & $-18.7 \pm 0.1$ & $-0.2 \pm 0.5$ & $-0.9 \pm 0.2$ &  & $\checkmark$ \\
EGS-9234 & $4.78$ & $-18.95 \pm 0.05$ & $-3.1 \pm 0.2$ & $-1.1 \pm 0.8$ &  &  \\
COSMOS-9836 & $4.92$ & $-19.28 \pm 0.06$ & $-1.6 \pm 0.3$ & $1.0 \pm 0.2$ & $\checkmark$ &  \\
UDS-23419 & $5.52$ & $-19.78 \pm 0.02$ & $-1.89 \pm 0.08$ & $0.20 \pm 0.06$ & $\checkmark$ &  \\
UDS-37438 & $5.9$ & $-19.76 \pm 0.04$ & $-3.1 \pm 0.2$ & $-1.0 \pm 0.8$ &  &  \\
EGS-67844 & $6.97$ & $-19.78 \pm 0.03$ & $-3.3 \pm 0.1$ & $0.0 \pm 0.7$ &  &  \\
EGS-8752 & $8.36$ & $-19.52 \pm 0.02$ & $-1.33 \pm 0.07$ & $0.4 \pm 0.1$ & $\checkmark$ &  \\
\bottomrule
\end{tabular}

\end{center}
\begin{center}
\begin{tabular}{llllll}
\toprule
 & $A_{\mathrm{FUV}}$ & $A_{\mathrm{V}}$ & $S=A_{\mathrm{FUV}}/A_\mathrm{V}$ & $\delta$ & $\mathrm{H}\alpha/\mathrm{H}\beta$ \\
ID &  &  &  &  &  \\
\midrule
UDS-23982 & $1.602 \pm 0.010$ & $0.379 \pm 0.009$ & $4.2 \pm 0.1$ & $-0.60 \pm 0.01$ & $>4.1$ \\
EGS-16282 & $0.5 \pm 0.1$ & $0.32 \pm 0.08$ & $1.7 \pm 0.7$ & $0.2 \pm 0.2$ & $>3.42$ \\
COSMOS-18263 & $3.373 \pm 0.003$ & $2.128 \pm 0.003$ & $1.585 \pm 0.003$ & 0.3 & $4.23^{+0.73}_{-0.60}$ \\
UDS-14832 & $1.31 \pm 0.05$ & $0.32 \pm 0.02$ & $4.1 \pm 0.4$ & $-1.00 \pm 0.02$ & $4.10^{+1.66}_{-0.92}$ \\
EGS-19300 & $5.475 \pm 0.001$ & $3.306 \pm 0.005$ & $1.656 \pm 0.003$ & 0.3 & $9.40^{+1.30}_{-1.03}$ \\
UDS-4854 & $2.727 \pm 0.004$ & $0.832 \pm 0.003$ & $3.28 \pm 0.01$ & $-0.300 \pm 0.003$ & $4.46^{+0.98}_{-0.70}$ \\
EGS-9234 & $0.03 \pm 0.05$ & $0.01 \pm 0.02$ & $10.0 \pm 30.0$ & $-0.3 \pm 0.5$ & $2.22^{+1.64}_{-0.96}$ \\
COSMOS-9836 & $4.1691 \pm 0.0003$ & $3.0101 \pm 0.0008$ & $1.3850 \pm 0.0004$ & 0.3 & $3.87^{+1.68}_{-0.93}$ \\
UDS-23419 &   &   &   &   &   \\
UDS-37438 & $0.6 \pm 0.2$ & $0.4 \pm 0.1$ & $2.0 \pm 2.0$ & $0.1 \pm 0.2$ & $2.54^{+0.38}_{-0.49}$ \\
EGS-67844 & $0.004 \pm 0.007$ & $0.001 \pm 0.003$ & $10.0 \pm 30.0$ & $-0.3 \pm 0.4$ & $>2.14$ \\
EGS-8752 & $5.48 \pm 0.09$ & $3.3 \pm 0.1$ & $1.64 \pm 0.06$ & 0.3 &   \\
\bottomrule
\end{tabular}

\end{center}

\end{table*}

\end{document}